\documentclass{article}
\usepackage[a4paper, total={6in, 9in}]{geometry}

\usepackage{url,lineno}
\usepackage{graphicx, mathrsfs, amssymb}
\usepackage{multirow, authblk}
\usepackage{rotating}
\usepackage{booktabs, amsmath}
\usepackage{ulem}
\usepackage{natbib}

\usepackage[draft]{changes}
\usepackage{pdflscape}
\usepackage[english]{babel}
\usepackage[dvipsnames]{xcolor}
\usepackage{makecell}

\usepackage{hyperref} % load once, after other packages
\usepackage{pdfpages}
\usepackage[nolist]{acronym}
\usepackage{array}
\usepackage{arydshln}
\usepackage{hyperref}

\title{Assessing Predictive Reliability and Biological Consistency of Gene Imputation Methods in Spatial Transcriptomics}

\author[1]{Amit Kumar}
\author[1]{Maninder Kaur}
\author[1]{Sudeepta Mishra}
\author[2,$\dagger$]{Raghvendra Mall}
\author[3,$\dagger$]{Sukrit Gupta}

\affil[1]{Department of Computer Science and Engineering, Indian Institute of Technology Ropar, Rupnagar, India}
\affil[2]{Department of Translational Medicine, Sidra Medicine, Doha, Qatar}
\affil[3]{Department of Biomedical Engineering, Indian Institute of Technology Ropar, Rupnagar, India}
\affil[$\dagger$]{Corresponding authors. Emails: \texttt{raghvendramall@ieee.org}, \texttt{sukrit@iitrpr.ac.in}}

\begin{document}

\begin{acronym}[nolist]
\acro{scRNA-seq}{single-cell RNA sequencing}
\acro{ST}{Spatial Transcriptomics}
\acro{DL}{deep learning}
\acro{HVG}{highly variable genes}
\acro{MSE}{mean squared error}
\acro{MAE}{mean absolute error}
\acro{SRCC}{Spearman rank correlation coefficient}
\acro{MAPE}{mean absolute percentage error}
\acro{SpaGE}{Spatial Gene Enhancement}
\acro{PCC}{Pearson correlation coefficient}
\acro{LR}{learning rate}
\acro{PCA}{principal component analysis}
\acro{VISc}{visual cortex}
\acro{SMSc}{somatosensory cortex}
\acro{POR}{pre-optic region}
\acro{SOTA}{state-of-the-art}
\acro{HS}{Homo sapiens}
\acro{UMAP}{Uniform Manifold Approximation and Projection}
\acro{SVD}{singular value decomposition}
\acro{gimVI} {Gene Imputation with Variational Inference}
\acro{ELBO}{evidence lower bound}
\acro{KL}{Kullback--Leibler}
\acro{scVI}{single-cell Variational Inference}
\acro{VAE}{Variational Autoencoder}
\acro{ReST}{Recursive Style Transfer}
\acro{CASPER}{Cross-modal Alignment of Spatial and single-cell Profiles for Expression Recovery}
\acro{ARI}{Adjusted Rand Index}
\acro{AMI}{Adjusted Mutual Information}
\acro{NMI}{Normalized Mutual Information}
\acro{GNN}{Graph Neural Networks}
\acro{MLP}{Multilayer Perceptron}
\acro{SpaIM}{Spatial Transcriptomics Imputation}
\acro{ZINB}{zero-inflated negative binomial}
\acro{JVAE}{Joint Variational Autoencoder}

\end{acronym}

% \firstpage{1}

\maketitle

\begin{abstract}
% Spatial Transcriptomics (ST) preserves tissue architecture but provides a limited numbers of genes which is far less than single-cell RNA sequencing (scRNA-seq). But scRNA-seq provides full gene expression profile but lose the spatial location of the tissue. Combining these two technology provide fullset gene expression with spatial location, which help to provide the deeper undestanding of the tissue architechture  and underlying biological processes. There are sevral imputation methods out of which this study focuses on eight methods named as gimVI, SpaGE, Tangram, stDiff, SpaIM, SpaGene, VISTA, and CASPER on five paired ST-scRNA-seq datasets spanning mouse brain, human lung, colitis, and breast cancer, using five-fold gene-wise cross-validation. In addition to Pearson correlation coefficient (PCC),  Spearman rank correlation coefficient (SRCC), and Mean Absolute Percentage Error (MAPE), we evaluate cell clustering, highly variable gene recovery, and pathway-level gene-wise SRCC.

Spatial transcriptomics (ST) maintains tissue architecture while also allowing spatially resolved gene expression profiling. Although sequencing-based ST platforms like Visium allow transcriptome-wide profiling, targeted imaging-based platforms, for example Xenium, usually measure a predefined panel consisting of a few hundred to a few thousand genes.
Numerous computational methods have been proposed to predict unmeasured genes using single-cell RNA sequencing (scRNA-seq) reference data. However, their ability to recover biologically meaningful expression remains insufficiently characterized. We benchmark eight methods (gimVI, SpaGE, Tangram, stDiff, SpaIM, SpaGene, VISTA, and CASPER) on five paired ST-scRNA-seq datasets spanning mouse brain, human lung, colitis, and breast cancer, using five-fold gene-wise cross-validation. In addition to Pearson correlation coefficient (PCC),  Spearman rank correlation coefficient (SRCC), and Mean Absolute Percentage Error (MAPE), we evaluate cell clustering, highly variable gene recovery, and pathway-level gene-wise SRCC.

No single method performs best across all datasets or evaluation metrics. SpaGE, Tangram, SpaIM and CASPER achieve the highest correlations, although absolute accuracy is modest, with the best PCC ranging from 0.173 (STARmap, Tangram) to 0.403 (breast cancer, SpaGE). SpaIM and CASPER achieve the highest PCC on seqFISH and UC1\_NI, respectively. VISTA best preserves cellular organization on the colitis (UC1\_NI) and breast cancer datasets (Adjusted Rand Index 0.703 and 0.672, respectively), yet its pathway-level SRCC on STARmap remains below 0.09, whereas Tangram achieves 0.156-0.195. Our findings indicate that strong aggregate reconstruction does not ensure preservation of cellular structure or pathway-level signal. Therefore, method selection should be guided by the downstream biological question.

% There is no one method that always outperforms all others on all datasets and all evaluation metrics. SpaGE, Tangram, SpaIM and CASPER achieve competitive correlations, with the highest PCC ranging from 0.173 (STARmap, Tangram) to 0.403 (breast cancer, SpaGE). \ac{SpaIM} performs best on seqFISH (PCC 0.227, SRCC 0.338). CASPER obtains the highest PCC on UC1\_NI (0.341). Correlation and error metrics show huge differences: Tangram has the second highest SRCC on seqFISH (0.332) but the highest MAPE (655.566) in comparison to 37.017 for gimVI. VISTA has the highest clustering agreement on UC1\_NI and breast cancer (Adjusted Rand Index (ARI) 0.703 and 0.672, respectively) and the lowest MAPE on three datasets. Its pathway-level SRCC on STARmap, however, remains below 0.09, whereas Tangram's is between 0.156 and 0.195. These results highlight how crucial it is to assess imputation techniques using complementary metrics and datasets.

\end{abstract}

{{Keywords:} Deep Learning, Spatial Transcriptomics, Spatial Gene Expression Imputation, Single-Cell RNA-Seq, Computational Pathology, Histopathology Imaging. } % These must be taken from the original version of the article. 

\section{Introduction}

\ac{ST} has opened new possibilities for understanding how gene expression is organized within intact tissues, providing a bridge between molecular biology and histopathology. However, whereas sequencing-based \ac{ST} technologies like 10x Genomics' Visium allow transcriptome-wide profiling, targeted imaging-based technologies such as Xenium generally measure a predefined panel of several hundred to a few thousand genes, which leaves many genes unmeasured. Recently developed methods, including DeepSGE \citep{deepsge} and DeepSpot \citep{deepspot}, use histology data together with deep neural networks to predict where genes are expressed in tissue by analysing both structure and spatial relationships. In contrast, \ac{scRNA-seq} captures genome-wide expression across individual cells but loses spatial context because tissues must be dissociated. Combining these two complementary modalities to predict unmeasured genes is thus a key computational challenge in spatial omics and a requirement for mapping cell states, identifying disease biomarkers at the cellular level, and capturing micro-environmental context within intact tissue. Combining complementary molecular data sources has likewise shown potential for detecting disease-associated genomic alterations \citep{yuan2021novel}.

To address this gap between these two technologies, various ideas were proposed, such as Probabilistic models like gimVI \citep{gimVI}, which use variational inference to model gene expression imputation jointly, and optimal transport methods such as SpaOTsc \citep{SpaOTsc}, which map \ac{scRNA-seq} data to spatial coordinates. SpaGE \citep{spage} uses domain adaptation with partial least squares regression to predict remaining genes from shared gene sets, and Tangram \citep{tangram2021deep} extends this framework using \ac{DL} to align \ac{scRNA-seq} profiles with tissue locations. More recent methods, such as stPlus \citep{stplus}, learn joint embeddings of spatial and single-cell data, and stDiff \citep{stdiff} uses a diffusion-based approach to get the remaining spatial gene expression from observed genes and \ac{scRNA-seq} references. \ac{CASPER} \citep{kumar2025casper} instead utilises cross-attention \citep{attention}, letting each spatial spot attend to cell-type centroids derived from \ac{scRNA-seq} to predict unmeasured genes. Further methods draw on generative modelling; for example, \ac{SpaIM} \citep{SpaIM} uses style transfer \citep{StyleTransfer} and SpaGene \citep{SpaGene} uses adversarial learning \citep{goodfellow2014generative}. Despite this variety, these methods are typically compared on gene-level correlation and error metrics, often on a few datasets from a single technology.

Although these methods' main aim is to bridge the gap between \ac{ST} and \ac{scRNA-seq} by imputing the remaining genes from the \ac{ST}, these genes are rarely an endpoint. This study apply several downstream analysis to find the biological consistency like pathway analysis, cell-state annotation using clustering and analysis of \ac{HVG}, which a gene level score does not reveal. This raises questions that the existing assessments do not address. Do techniques that successfully recover individual genes also successfully recover the coordinated programs to which those genes belong? Does the rating of a method depend on the dataset or is it consistent across tissues and technologies? And if there is a difference across approaches, does it show up in gene-level scores or just when expression is read through pathways? We address these queries with a comparative study that assesses spatial gene-expression prediction at two levels, individual genes and the pathways they form, so that practitioners can select methods according to the biological question rather than a single aggregate score.

\section{Related Work}
\ac{ST} preserves the spatial organisation of cells within tissues, but many imaging-based technologies measure only a limited gene panel compared with the near-transcriptome-wide coverage of \ac{scRNA-seq}. This has motivated computational methods that use \ac{scRNA-seq} as a reference to infer genes unmeasured in spatial data. Existing approaches differ mainly in how they align the two modalities and transfer information between them and can be grouped into four families.

\textbf{Alignment and mapping based methods:} \ac{SpaGE} \citep{spage} applies \ac{PCA} separately to the shared genes of each modality, uses \ac{SVD} on the similarity of the components to obtain shared principal vectors, and estimates unmeasured genes from weighted nearest \ac{scRNA-seq} neighbors in the aligned space. Tangram \citep{tangram2021deep} instead learns a probabilistic mapping between \ac{scRNA-seq} cells and spatial locations, optimized so that projected reference expression reproduces the measured spatial profile, and projects unmeasured genes through the same mapping. Both methods are simple and interpretable, but \ac{SpaGE} relies on a linear representation and Tangram on how well the shared genes capture the correspondence and alignment between the datasets.

\textbf{Deep generative methods:} \ac{gimVI} \citep{gimVI} extends \ac{scVI} with a shared latent space and modality-specific observation models, trained by maximizing the \ac{ELBO} loss, and imputes genes through posterior inference via the decoder. stDiff \citep{stdiff} and SpaLSTF \citep{SpaLSTF} employ diffusion modeling, learning gene dependencies from the reference through forward noising and reverse denoising, with the observed spatial genes conditioning the generation of missing ones. SpaLSTF also integrates a bidirectional LSTM and a cross-covariance attention Transformer to capture contextual dependencies among cell states and relationships between genes. These models capture nonlinear transcriptional variation, though \ac{gimVI} does not model spatial neighborhoods and stDiff incurs added computational cost from iterative denoising.

\textbf{Cross-domain translation methods:} \ac{SpaIM} casts imputation as style transfer, combining biological content shared across modalities with spatial-specific style through an \ac{ST} autoencoder and a generator. SpaGene \citep{SpaGene} uses adversarial training to reduce the discrepancy between the spatial and \ac{scRNA-seq} distributions and learns a cross-modal transformation that recovers unobserved genes. Both model technological differences between modalities explicitly rather than removing them during alignment.

\textbf{Attention- and graph-based methods.} \ac{CASPER} \citep{kumar2025casper} clusters \ac{scRNA-seq} cells into cell-type centroids and lets each spatial spot attend to the most relevant ones through cross-attention, trained by masked spatial reconstruction. This replaces a single global mapping with spot-specific queries and yields interpretable spot-to-cell-type weights. VISTA \citep{VISTA} combines representation learning with graph-based modeling so that a cell's expression is informed by its neighbors, letting tissue organization shape the learned representation directly.

The methods in this study were chosen to span these directions rather than include approaches with closely related assumptions: \ac{SpaGE} and Tangram for alignment and mapping, \ac{gimVI} and stDiff for generative modelling, \ac{SpaIM} and SpaGene for cross-domain translation, and \ac{CASPER} and VISTA for attention- and graph-based modelling. Together, they form a varied set of baselines for investigating how different information sharing strategies from scRNA-seq to spatial data affect the reconstruction of unmeasured genes. Table~\ref{tab:design} summarizes how the benchmarked methods handle platform-specific differences between \ac{ST} and \ac{scRNA-seq} data and whether they explicitly incorporate spatial coordinates into gene-expression prediction.

\begin{table}[t]
\centering
\caption{Design choices of the benchmarked methods. \emph{Correspondence}: how spatial cells are linked to the reference. \emph{Platform shift}: how technical differences between modalities are handled. \emph{Spatial}: whether spatial coordinates inform the prediction.}
\label{tab:design}
\small
\resizebox{\textwidth}{!}{%
\begin{tabular}{llllc}
\toprule
Family & Method & Correspondence & Platform shift & Spatial \\
\midrule
Alignment / mapping & \ac{SpaGE}   & explicit, reference cells ($k$NN) & removed (aligned PCA) & -- \\
                    & Tangram      & explicit, cell-to-location map     & implicit in mapping   & -- \\
\cdashline{1-5}
Deep generative     & \ac{gimVI}   & shared latent space                & modality-specific likelihoods & -- \\
                    & stDiff       & conditional generation             & not modeled           & -- \\
\cdashline{1-5}
Cross-domain        & \ac{SpaIM}        & content/style decomposition        & modeled (style)       & -- \\
                    & SpaGene      & translated latent space            & modeled (adversarial) & -- \\
\cdashline{1-5}
Attention + Graph   & \ac{CASPER}       & explicit, cell-type centroids (attention) & learned encoders & -- \\
                    & VISTA        & shared latent + spatial graph      & domain adaptation     & \checkmark \\
\bottomrule
\end{tabular}
}
% VERIFY each cell against the original papers before submission.
\end{table}

\section{Materials \& Methods}

This study investigates the imputation of unmeasured genes in \ac{ST} data using reference \ac{scRNA-seq}. To systematically evaluate the significance of different computational methods, we establish a comprehensive benchmarking framework. In the following section, we describe the dataset collection, preprocessing, implementation of computational methods and performance evaluation.

\subsection{Model Training Pipeline}
% \added{Before performing gene-wise cross-validation, cells and genes with total expression counts of zero were excluded from both the ST and scRNA-seq datasets. The genes shared between the two modalities were subsequently identified and aligned in an identical gene order. The expression profiles were then normalized to a total count of $10^4$ per cell, after which log1p transformation was applied.}

For the separate dataset, the genes common between the \ac{ST} and scRNA-seq modalities are first identified to create an aligned expression space. To assess the ability of different methods to impute unmeasured genes, we employ a five-fold gene-wise cross-validation strategy.
For each fold, around 80\% of common genes are used for taining or observed  ($\boldsymbol{X}_{\mathrm{obs}}^{\mathrm{ST}}$), while 20\% are used as testing or target genes ($\boldsymbol{\hat{Y}}_{\mathrm{tar}}^{\mathrm{ST}}$). The scRNA-seq data acts as the reference modality, showing insights into both training and testing genes.Since the ground-truth spatial expression of 
truly unmeasured genes is not present, this strategy simulates the missing-gene imputation scenario by withholding a subset of measured spatial genes.

Each computational method aims to develop a mapping function \( f_{\theta} \) to reconstruct the gene expression of testing genes, based on observed spatial expression and the scRNA-seq reference.
\begin{equation*}
\hat{\boldsymbol{Y}}_{\mathrm{tar}}^{\mathrm{ST}}
=
f_{\theta}
\left(
\boldsymbol{X}_{\mathrm{obs}}^{\mathrm{ST}},
\boldsymbol{X}^{\mathrm{SC}}
\right)
\end{equation*}
where $\hat{\boldsymbol{Y}}_{\mathrm{tar}}^{\mathrm{ST}}$ represents the predicted expression values of the unmeasured genes and $\theta$ denotes the learnable parameters of the corresponding model.

Since the ground-truth spatial expression of truly unmeasured genes is unavailable, a gene-wise cross-validation strategy was employed to simulate the missing-gene imputation scenario. In each fold, the observed common genes were utilized for training, alignment, or feature learning between the ST and scRNA-seq datasets, depending on the method-specific methodology. The held-out genes were excluded from the spatial input, while their corresponding expression profiles were retained in the scRNA-seq reference to enable imputation. The original spatial expression of the held-out genes served as ground truth for quantitative evaluation.

The gene divisions are generated using five-fold cross-validation with shuffling under a fixed random seed to ensure identical train-test gene splits across all methods. Importantly, the split is performed only over genes gathered by \ac{ST} data due to the unavailability of ground truth for unmeasured genes. Each method is trained according to its original learning goal and architecture, while the same observed and held-out genes are used to provide a uniform comparison. After training, predictions are generated for the target genes and compared with their corresponding ground-truth spatial expression values. The final performance is reported as the mean and standard deviation across all five folds.

\noindent \textbf{SpaGE: }
SpaGE aligns \ac{ST} and \ac{scRNA-seq} data by identifying a shared gene expression space through \ac{PCA}. It uses singular value decomposition (SVD) and principal vector alignment to establish cross-modal similarities, followed by nearest-neighbor-based imputation of unmeasured spatial genes:
\begin{equation*}
\hat{Y}_{ig}^{\mathrm{ST}} =
\frac{
\sum_{j \in \mathcal{N}_{k}(i)} w_{ij} X_{jg}^{\mathrm{SC}}
}{
\sum_{j \in \mathcal{N}_{k}(i)} w_{ij}
}
\end{equation*}

\noindent where, \(\mathcal{N}_k(i)\) represents the nearest scRNA-seq neighbors of spatial cell \(i\), \(w_{ij}\) is the similarity-based weight, and \(X_{jg}^{\mathrm{SC}}\) denotes the reference expression of gene \(g\). This is a generalized weighted-neighbor formulation of SpaGE's expression transfer.

\noindent \textbf{Tangram: } Tangram formulates gene expression imputation as an optimization problem that maps scRNA-seq cells to spatial locations. It learns a cell-to-space mapping matrix by maximizing agreement between observed spatial expression and expression reconstructed from the reference data. The predicted gene expression is computed as:
\begin{equation*}
\hat{\mathbf{Y}}^{\mathrm{ST}}
=
\mathbf{M}^{\top}\mathbf{X}^{\mathrm{SC}},
\end{equation*}

\noindent where
$\mathbf{M}\in\mathbb{R}^{N_{\mathrm{SC}}\times N_{\mathrm{ST}}}$
represents the learned mapping matrix,
$\mathbf{X}^{\mathrm{SC}}$ denotes the scRNA-seq
expression matrix, and
$\hat{\mathbf{Y}}^{\mathrm{ST}}$ represents the predicted
spatial gene-expression matrix.
A simplified gene-expression similarity objective is:

\begin{equation*}
\mathscr{L}_{\mathrm{Tangram}}
=
-\sum_{g\in\mathcal{G}_{\mathrm{shared}}}
\operatorname{cos}
\left(
\mathbf{x}_{g}^{\mathrm{ST}},
\left(
\mathbf{M}^{\top}\mathbf{X}^{\mathrm{SC}}
\right)_{:,g}
\right).
\end{equation*}

\noindent where \(\operatorname{cos}(\cdot,\cdot)\) represents cosine similarity and \(G_{\mathrm{shared}}\) denotes the shared observed genes. Tangram's full optimization objective includes additional terms.

\noindent \textbf{gimVI: } gimVI employs a variational autoencoder (VAE) framework to integrate \ac{ST} and scRNA-seq data into a shared latent space. It models modality-specific gene expression distributions while learning common representations, enabling the imputation of unmeasured spatial genes. The objective is based on maximizing the \ac{ELBO}:
\begin{equation}
\mathscr{L}_{\mathrm{gimVI}}
=
\sum_{m\in\{\mathrm{ST},\mathrm{SC}\}}
\left[
\mathbb{E}_{q_{\boldsymbol{\phi}}^m
(\mathbf{z}\mid\mathbf{x})}
\left[
\log p_{\boldsymbol{\theta}}^m
(\mathbf{x}\mid\mathbf{z})
\right]
-
D_{\mathrm{KL}}
\left(
q_{\boldsymbol{\phi}}^m
(\mathbf{z}\mid\mathbf{x})
\parallel
p(\mathbf{z})
\right)
\right].
\label{eq:ELBO}
\end{equation}

\noindent Here, \(q_\phi^m\) and \(p_\theta^m\) represent the modality-specific variational posterior and observation model, respectively, while \(p(z)\) is the shared latent prior.

\noindent \textbf{stDiff: } stDiff employs a denoising diffusion probabilistic model to impute unmeasured gene expression in \ac{ST} using \ac{scRNA-seq} as a reference. The forward diffusion process gradually introduces Gaussian noise into gene expression profiles, while a conditional denoising network learns to reconstruct the original expression patterns. The forward process is formulated as
\begin{equation*}
\mathbf{x}_t
=
\sqrt{\bar{\alpha}_t}\mathbf{x}_0
+
\sqrt{1-\bar{\alpha}_t}\boldsymbol{\epsilon},
\qquad
\boldsymbol{\epsilon}
\sim
\mathcal{N}(\mathbf{0},\mathbf{I}),
\end{equation*}

where $\mathbf{x}_0$ denotes the original gene-expression vector, $\mathbf{x}_t$ represents the noisy expression vector at time step $t$, and $\bar{\alpha}_t$ is the cumulative noise schedule. The denoising network is optimized using
\begin{equation*}
\mathscr{L}_{\mathrm{diff}}
=
\mathbb{E}_{\mathbf{x}_0,t,\boldsymbol{\epsilon}}
\left[
\left\|
\boldsymbol{\epsilon}
-
\boldsymbol{\epsilon}_{\boldsymbol{\theta}}
(\mathbf{x}_t,t,\mathbf{c})
\right\|_2^2
\right],
\end{equation*}

where $\mathbf{c}$ denotes the conditioning information
derived from shared genes, and
$\boldsymbol{\epsilon}_{\boldsymbol{\theta}}$
represents the noise predicted by the denoising network,
parameterized by $\boldsymbol{\theta}$.

\noindent \textbf{\ac{SpaIM}: }
\ac{SpaIM} introduces a style transfer-based framework for spatial gene expression imputation by disentangling shared biological content from modality-specific expression patterns. The framework incorporates an \ac{ST} autoencoder and an \ac{ST} generator constructed using  \ac{ReST} layers. The content and style representations are fused through
\begin{equation*}
\mathbf{p}^{(k)}
=
D^{(k)}
\left(
\mathbf{h}^{(L-k+1)}
\odot
\mathbf{g}^{(L-k+1)}
\right)
+
\mathbf{p}^{(k-1)},
\end{equation*}
where $\mathbf{h}$ and $\mathbf{g}$ denote the content and style representations, respectively, $D^{(k)}$ represents the decoder at layer $k$, and $\odot$ denotes element-wise multiplication. The learned ST-specific style is transferred to scRNA-seq-derived content to reconstruct the expression of unmeasured genes.

\noindent \textbf{SpaGene:}
SpaGene employs an adversarial domain adaptation framework to integrate \ac{ST} and \ac{scRNA-seq} data for gene expression imputation. This method contains modality-specific encoder-decoder networks, bidirectional latent translators, and adversarial discriminators. The latent representations are obtained as
\begin{equation*}
\mathbf{Z}_{\mathrm{ST}}
=
E_{\mathrm{ST}}(\mathbf{X}^{\mathrm{ST}}),
\qquad
\mathbf{Z}_{\mathrm{SC}}
=
E_{\mathrm{SC}}(\mathbf{X}^{\mathrm{SC}}),
\end{equation*}

\noindent where $E_{\mathrm{ST}}$ and $E_{\mathrm{SC}}$ denote the corresponding encoder functions,
and $\mathbf{Z}_{\mathrm{ST}}$ and $\mathbf{Z}_{\mathrm{SC}}$ represent the modality-specific latent embedding matrices. Cross-modal translation is performed through
\begin{equation*}
\mathbf{Z}_{\mathrm{ST}\rightarrow\mathrm{SC}}
=
T_{\mathrm{ST}\rightarrow\mathrm{SC}}
(\mathbf{Z}_{\mathrm{ST}}),
\end{equation*}

\noindent where $T_{\mathrm{ST}\rightarrow\mathrm{SC}}$ maps spatial latent representations into the
scRNA-seq latent domain. Adversarial learning encourages the translated representations to
resemble those of the target modality, facilitating cross-modal gene-expression prediction.

\noindent\textbf{\ac{CASPER}:}
\ac{CASPER} employs a cross-attention-based \ac{DL} framework to impute unmeasured genes in \ac{ST} using scRNA-seq-derived cell cluster centroids as reference information. Separate encoders project spatial expression profiles and scRNA-seq centroids into a common latent representation. Multi-head cross-attention captures relationships between spatial cells and reference cell populations, enabling the prediction of missing gene expression. The attention mechanism is formulated as
\begin{equation*}
\operatorname{Attention}(\mathbf{Q},\mathbf{K},\mathbf{V})
=
\operatorname{softmax}
\left(
\frac{\mathbf{Q}\mathbf{K}^{\top}}{\sqrt{d_k}}
\right)\mathbf{V},
\end{equation*}

\noindent where $\mathbf{Q}=E_{\mathrm{ST}}(\mathbf{X}^{\mathrm{ST}})$
represents spatial queries, while $\mathbf{K}=\mathbf{V}=E_{\mathrm{SC}}(\mathbf{C}^{\mathrm{SC}})$ denote encoded scRNA-seq cluster centroids.
Here, $\mathbf{C}^{\mathrm{SC}}$ represents the scRNA-seq-derived centroid matrix, and $d_k$ denotes the key dimension. The predicted expression is then obtained as:
\begin{equation*}
\hat{\mathbf{Y}}^{\mathrm{ST}}
=
\operatorname{Decoder}(\mathbf{Q},\mathbf{K},\mathbf{V})
\mathbf{W}_o
+
\mathbf{b}_o,
\end{equation*}

\noindent where $\mathbf{W}_o$ and $\mathbf{b}_o$ represent the learnable weight matrix and bias vector of the final prediction layer, respectively.

% \subsection{Variational Inference and Graph Neural Networks}
\noindent \textbf{VISTA:} VISTA  proposes a joint probabilistic framework that merges \ac{ST} and \ac{scRNA-seq} via variational inference and representation learning on graphs. The joint model uses MLP for encoding of gene expression data and \ac{GNN} for capturing the spatial dependency between the adjacent cells. Both encodings are unified into a \ac{JVAE} that is able to learn a shared latent space while considering different distributional characteristics for each modality. In particular, the scRNA-seq expression is modeled by a  \ac{ZINB} distribution, and the spatial gene expression is modeled by a negative binomial (NB) distribution. For scaling up to large scale spatial datasets, VISTA uses graph sampling and stochastic optimization methods. The outcome of this process is a generative model, which can predict the values of unknown spatial genes.
The approximate posterior distribution in VISTA involves both the gene expression data and spatial neighborhoods that allow inference of underlying cellular states and is conceptually represented by:

\begin{equation*}
q_{\boldsymbol{\phi}}
\left(
\mathbf{z}_n, l_n
\mid
\mathbf{x}_n, s_n, \mathcal{N}_n
\right)
\label{eq:vista_posterior}
\end{equation*}

\noindent where \(\mathbf z_n\) stands for the latent space representation of cell \(n\), \(l_n\) is the latent space depth-sequence variable, \(s_n\) is the modality and \(\mathcal N_n\) is its spatial neighborhood. The probabilistic learning objective can be summarized using the evidence lower bound (ELBO) which is same as Equation \ref{eq:ELBO}.

\begin{figure}[h]
\centering
\includegraphics[width=0.95\columnwidth]{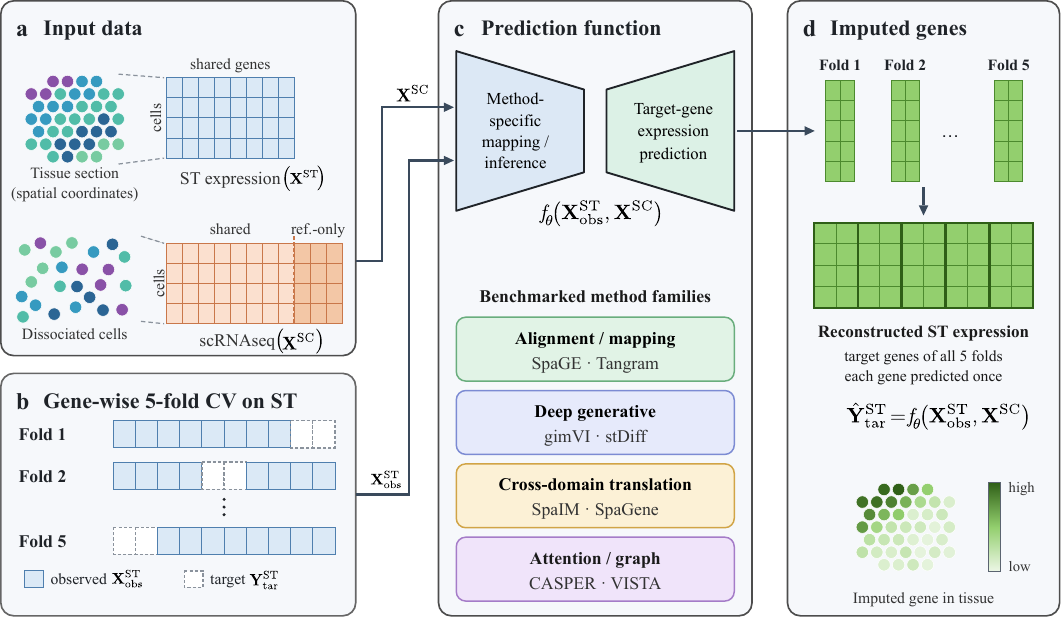}
\caption{Schematic representation of the gene expression imputation framework involves using the observed \ac{ST} expression matrix ($\mathbf{X}_{\mathrm{obs}}^{\mathrm{ST}}$) and the scRNA-seq reference matrix ($\mathbf{X}^{\mathrm{SC}}$) as inputs to a mapping function $f_{\theta}$, which predicts the expression of held-out genes ($\mathbf{\hat{Y}}_{\mathrm{tar}}^{\mathrm{ST}}$). A five-fold gene-wise cross-validation strategy is used, with 80\% of common genes as observed and 20\% as target genes. Predicted expression values are compared with the actual spatial expression ($\mathbf{Y}_{\mathrm{tar}}^{\mathrm{ST}}$) to evaluate imputation performance.} 
\label{fig:res}
\end{figure}

\section{Experiments and Results}
% For the task of predicting missing gene expression in , in this section, we provide an extensive experimental evaluation of various computational and \ac{DL}-based approaches. The assessed methods are compared using a consistent gene-wise cross-validation configuration across several \ac{ST} and scRNA-seq datasets. We further evaluate the consistency between predicted and observed expression distributions using supplementary metrics including \ac{PCC}, \ac{SRCC} and \ac{MAPE}.

 In this section, we present a comprehensive experimental evaluation of various computational methods for imputing unmeasured genes in \ac{ST} data using scRNA-seq as a reference. We systematically compare the predictive performance of these methods using standard quantitative metrics, including \ac{PCC} \citep{pearson1895correlation}, \ac{SRCC} \citep{blondel2020fast}, and \ac{MAPE}. Beyond these conventional metrics, we conduct additional analyses focusing on \ac{HVG}, top-performing predicted genes, and biologically relevant pathways to assess the robustness, reliability, and biological relevance of the imputed gene expression profiles.

\subsection{Experimental Setup}
A multi-GPU workstation with NVIDIA RTX PRO 6000 Blackwell Max-Q GPUs, each with about 96 GB of VRAM, was used for all training and inference processes. The system takes advantage of CUDA 13.2, which allows for effective GPU acceleration for single-cell RNA-seq and large-scale \ac{ST} studies.

\subsection{Dataset Description}

We evaluate the proposed framework using five publicly available \ac{ST} datasets. These include  the (seqFISH/AllenVISp) \citep{seqFISH2019transcriptome_d2,allenVISp2018shared_d2}, STARmap/AllenVISp \citep{star2018three_d3,allenVISp2018shared_d2}, human ulcerative colitis tissue (UC1\_NI/scRNAseq) \citep{crunch_1}, a breast cancer tissue dataset BC\_data \citep{janesick2023high, dataset_4_10x}, and human lung cancer (lungsCAN/scRNAseq \citep{10xgenomics_lungsCAN_2024, kim2020lung}. The seqFISH and STARmap datasets are paired with scRNA-seq reference data derived from the mouse primary visual cortex, whereas the UC1\_NI, BC\_data, and lungsCAN datasets utilize human scRNA-seq references corresponding to their respective tissue origins and disease contexts.
Whilst both the ST and scRNA-sequencing datasets are from the same species and include biologically relevant tissues, they are obtained from distict biological sources. Thus these data are not sample matched and there is no direct cell-cell matching. The \ac{scRNA-seq} data can be used as reference ‘omics’ information to enable imputation of gene expression. Gene identifiers were standardized so that overlapping sets of genes could be recognised. No cross-species gene mapping or ortholog conversion is performed during data harmonization.\\
The paired \ac{scRNA-seq} references contain transcriptomes of thousands of single cells with a broader gene coverage, serving as transcriptional priors for gene imputation.
These datasets encompass multiple spatial profiling technologies (seqFISH and STARmap achieve high multiplexing through sequential imaging, while lungsCAN, UC1\_NI, BC\_data  are Xenium-based), enabling us to systematically compare the gene imputation performance of the evaluated methods across distinct spatial profiling technologies, tissue types, and biological contexts.
A summary for the dataset properties are shown in Table \ref{tab:datasets}.

\begin{table}[!ht]
\scriptsize
\centering
\caption{Summary of ST and scRNA-seq datasets used in the
benchmark. The datasets span multiple tissue types,
including the Visual Cortex (VISc), Ulcerative Colitis (UC),
Breast Cancer (BC), and Human Lung Cancer (HL).
Spatial observations represent individual cells,
including segmented cells in Xenium datasets.}
\label{tab:datasets}

\resizebox{\textwidth}{!}{
\begin{tabular}{c|cccc|c|cc}
\toprule

\textbf{Spatial/scRNA Data} &
\textbf{Tissue/Species} &
\textbf{Technology} &
\textbf{\# ST Cells} &
\textbf{\# ST Genes} &
\textbf{\# Common Genes} &
\textbf{\# scRNA Cells} &
\textbf{\# SC Genes} \\

\midrule

seqFISH/AllenVISp
& VISc/Mouse
& seqFISH+
& 913 & 10,000 & 9,782 & 14,249 & 34,617 \\

STARmap/AllenVISp
& VISc/Mouse
& STARmap
& 1,549 & 1,020 & 994 & 14,249 & 34,617 \\

UC1\_NI/scRNAseq
& UC/Human
& Xenium
& 80,037 & 460 & 456 & 171,013 & 18,615 \\

BC\_data/scRNAseq
& BC/Human
& Xenium
& 167,780 & 541 & 306 & 30,365 & 18,082 \\

lungsCAN/scRNAseq
& HL/Human
& Xenium
& 278,569 & 289 & 289 & 208,506 & 29,634 \\

\bottomrule
\end{tabular}
}
\end{table}

\subsection{Model Performance Comparison}

To ensure consistent preprocessing, all expression matrices were log$_{1p}$-normalized, and shared gene identifiers were harmonized between the \ac{ST} and \ac{scRNA-seq} modalities before downstream integration. 
Table \ref{tab:baseline_comparison} presents a quantitative comparison of eight gene-expression imputation methods including gimVI,
SpaGE, Tangram, stDiff, \ac{SpaIM}, SpaGene, VISTA, and \ac{CASPER} across
five \ac{ST} datasets. Performance is evaluated
using \ac{PCC}, \ac{SRCC}, and \ac{MAPE}, with results reported as mean $\pm$ standard deviation over five folds.

From Table \ref{tab:baseline_comparison}, it can be seen that across all five datasets with eight imputation methods. SpaGE is the top \ac{PCC} performer for lungsCAN and BC\_data and the top \ac{SRCC} performer for lungsCAN, UC1\_NI and BC\_data. It does very well against the benchmarks on the three Xenium datasets; however, it does relatively poorly on seqFISH and STARmap. Both Tangram and SpaIM perform well on the imaging datasets. For the seqFISH data, \ac{SpaIM} shows \ac{PCC} 0.227 and \ac{SRCC} 0.338, marginally better than Tangram's results, which are 0.225 and 0.332, respectively. Tangram is the best-performing algorithm when measured with \ac{PCC} on the STARmap dataset (with PCC 0.173), while \ac{SpaIM} is the best-performing algorithm when measured with \ac{SRCC} 0.179.
\ac{CASPER} reaches the best \ac{PCC} on UC1\_NI around 0.341, while on lungsCAN, it is very close to SpaGE in terms of \ac{PCC} (0.386 and 0.387). On BC\_data, \ac{CASPER}'s \ac{PCC} is 0.389, making it second to SpaGE. However, its correlation performance is poorer on seqFISH and STARmap. VISTA and gimVI show how correlation is different from reconstruction error. The \ac{MAPE} value of VISTA is the smallest in the datasets of lungsCAN, UC1\_NI, and BC, whereas that of gimVI is the smallest in seqFISH and STARmap. None of them have the highest correlations. stDiff yields very low \ac{PCC} and \ac{SRCC} values across most databases and yields the largest \ac{MAPE} on the lungsCAN, UC1\_NI, and BC\_data datasets.

\begin{table*}[t]
\centering
\caption{Comparison of gene-expression imputation methods across five \ac{ST} datasets. Results are reported as mean $\pm$ standard deviation over five folds. The best values are shown in \textbf{bold}, and second-best values are \underline{underlined}. Higher PCC and SRCC and lower gene-wise MAPE indicate better performance. $^*$ marks between the best-performing and second-best-performing methods (one-sided Mann--Whitney U test, $p < 0.05$, unadjusted).}
\label{tab:baseline_comparison}
\scriptsize
\setlength{\tabcolsep}{3pt}
\renewcommand{\arraystretch}{1.15}
\resizebox{\textwidth}{!}{%
\begin{tabular}{lcccccccc}
\toprule
\makecell[l]{\textbf{Dataset} \\ \textbf{/ Metric}}
& \textbf{gimVI} & \textbf{SpaGE} & \textbf{Tangram} & \textbf{stDiff} & \textbf{\ac{SpaIM}} & \textbf{SpaGene} & \textbf{VISTA} & \textbf{\ac{CASPER}} \\
\midrule

% seqFISH
\multicolumn{9}{c}{\textbf{seqFISH}} \\
\midrule
\ac{PCC} $\uparrow$ & $0.009 \pm 0.005$ & $0.117 \pm 0.002$ & $\underline{0.225 \pm 0.001}$ & $0.029 \pm 0.014$ & $\boldsymbol{0.227 \pm 0.002}^*$ & $0.201 \pm 0.002$ & $0.048 \pm 0.007$ & $0.110 \pm 0.009$ \\
\ac{SRCC} $\uparrow$ & $0.015 \pm 0.008$ & $0.158 \pm 0.003$ & $\underline{0.332 \pm 0.001}$ & $0.036 \pm 0.019$ & $\boldsymbol{0.338 \pm 0.001}^*$ & $0.290 \pm 0.004$ & $0.069 \pm 0.010$ & $0.159 \pm 0.004$ \\
\ac{MAPE} $\downarrow$ & $\boldsymbol{37.017 \pm 0.194}$ & $75.212 \pm 0.240$ & $655.566 \pm 12.355$ & $120.133 \pm 14.173$ & $41.924 \pm 0.316$ & $73.459 \pm 0.340$ & $\underline{41.239 \pm 0.419}$ & $74.887 \pm 1.456$ \\
\midrule
% STARmap
\multicolumn{9}{c}{\textbf{STARmap}} \\
\midrule
\ac{PCC} $\uparrow$ & $0.034 \pm 0.014$ & $0.140 \pm 0.007$ & $\boldsymbol{0.173 \pm 0.004}$ & $0.085 \pm 0.019$ & $\underline{0.172 \pm 0.003}$ & $0.139 \pm 0.008$ & $0.051 \pm 0.005$ & $0.128 \pm 0.008$ \\
\ac{SRCC} $\uparrow$ & $0.035 \pm 0.015$ & $0.135 \pm 0.008$ & $\underline{0.177 \pm 0.004}$ & $0.085 \pm 0.019$ & $\boldsymbol{0.179 \pm 0.003}$ & $0.137 \pm 0.006$ & $0.050 \pm 0.005$ & $0.130 \pm 0.008$ \\
\ac{MAPE} $\downarrow$ & $\boldsymbol{30.893 \pm 1.291}^*$ & $67.794 \pm 1.169$ & $315.473 \pm 8.373$ & $113.750 \pm 2.435$ & $33.500 \pm 0.632$ & $61.857 \pm 0.970$ & $\underline{33.241 \pm 1.016}$ & $68.769 \pm 1.854$ \\
\midrule
% UC1_NI
\multicolumn{9}{c}{\textbf{UC1\_NI}} \\
\midrule
\ac{PCC} $\uparrow$ & $0.198 \pm 0.027$ & $\underline{0.332 \pm 0.018}$ & $0.307 \pm 0.016$ & $0.199 \pm 0.010$ & $0.232 \pm 0.008$ & $0.305 \pm 0.017$ & $0.260 \pm 0.019$ & $\boldsymbol{0.341 \pm 0.021}$ \\
\ac{SRCC} $\uparrow$ & $0.172 \pm 0.021$ & $\boldsymbol{0.242 \pm 0.013}$ & $0.217 \pm 0.011$ & $0.097 \pm 0.009$ & $0.195 \pm 0.006$ & $0.200 \pm 0.015$ & $0.208 \pm 0.015$ & $\underline{0.230 \pm 0.013}$ \\
\ac{MAPE} $\downarrow$ & $83.292 \pm 1.047$ & $77.486 \pm 2.035$ & $74.904 \pm 1.167$ & $112.639 \pm 0.537$ & $\underline{72.894 \pm 0.694}$ & $81.191 \pm 2.445$ & $\boldsymbol{43.683 \pm 2.556}^*$ & $75.582 \pm 2.153$ \\
\midrule
% BC_data
\multicolumn{9}{c}{\textbf{BC\_data}} \\
\midrule
\ac{PCC} $\uparrow$ & $0.331 \pm 0.020$ & $\boldsymbol{0.403 \pm 0.017}$ & $0.381 \pm 0.017$ & $0.288 \pm 0.020$ & $0.332 \pm 0.023$ & $0.377 \pm 0.014$ & $0.342 \pm 0.019$ & $\underline{0.389 \pm 0.021}$ \\
\ac{SRCC} $\uparrow$ & $0.301 \pm 0.021$ & $\boldsymbol{0.328 \pm 0.019}$ & $0.318 \pm 0.019$ & $0.214 \pm 0.023$ & $0.308 \pm 0.021$ & $0.300 \pm 0.017$ & $0.307 \pm 0.020$ & $\underline{0.324 \pm 0.023}$ \\
\ac{MAPE} $\downarrow$ & $\underline{30.969 \pm 1.210}$ & $71.689 \pm 1.448$ & $95.909 \pm 0.297$ & $112.780 \pm 0.782$ & $58.539 \pm 2.803$ & $71.471 \pm 1.820$ & $\boldsymbol{30.531 \pm 1.249}$ & $88.727 \pm 0.767$ \\
% lungsCAN
\midrule
\multicolumn{9}{c}{\textbf{lungsCAN}} \\
\midrule
\ac{PCC} $\uparrow$ & $0.252 \pm 0.024$ & $\boldsymbol{0.387 \pm 0.013}$ & $0.341 \pm 0.019$ & $0.046 \pm 0.012$ & $0.326 \pm 0.015$ & $0.313 \pm 0.022$ & $0.268 \pm 0.031$ & $\underline{0.386 \pm 0.028}$ \\
\ac{SRCC} $\uparrow$ & $0.218 \pm 0.020$ & $\boldsymbol{0.282 \pm 0.015}$ & $0.268 \pm 0.018$ & $0.063 \pm 0.020$ & $\underline{0.274 \pm 0.014}$ & $0.230 \pm 0.021$ & $0.224 \pm 0.025$ & $0.273 \pm 0.022$ \\
\ac{MAPE} $\downarrow$ & $\underline{42.013 \pm 2.717}$ & $75.535 \pm 1.333$ & $87.995 \pm 1.584$ & $92.475 \pm 5.820$ & $76.746 \pm 1.542$ & $81.454 \pm 1.610$ & $\boldsymbol{40.718 \pm 3.204}$ & $92.384 \pm 0.955$ \\

\bottomrule
\end{tabular}%
}
\end{table*}

\subsection{Evaluation of Cellular Clustering Consistency}
For \ac{ST} datasets that do not have independent cell-type annotations, we assessed how consistent the clustering was between the authentic and imputed expression profiles. The predictions for held-out target genes from each of the five cross-validation folds were joined by column to build a fully imputed expression matrix that covers the genes shared between the \ac{scRNA-seq} reference and the \ac{ST} datasets. No gene expression values from the original observations were kept in the final imputed matrix. The original expression matrix and the imputed one were matched by using the same spatial cells and the same gene order. PCA was conducted separately on each of the two expression matrices, after which a neighborhood graph was built using 30 principal components and 30 nearest neighbors with the Euclidean distance metric. Leiden clustering was then carried out at a resolution of 1.0. The same clustering parameters were applied to both expression matrices to ensure the comparison remained consistent. The resulting clustering assignments were compared using four metrics: \ac{AMI} \citep{AMI}, \ac{ARI} \citep{ARI}, homogeneity \citep{Homo}, and \ac{NMI} \citep{NMI}.

% (\ac{AMI} \citep{AMI}, \ac{ARI} \citep{ARI}, Homogeneity \citep{Homo}, \ac{NMI} \citep{NMI}) 

\begin{table*}[t]
\centering
\caption{Consistency of clustering between original and fully imputed expression matrices across five \ac{ST} datasets. The reference clustering labels were derived from the original ST expression profiles with Leiden clustering. Larger values denote stronger clustering agreement. The best results appear in \textbf{bold}, while the second-best results are \underline{underlined}}
\label{tab:clustering_results}
\scriptsize
\renewcommand{\arraystretch}{0.90}
\setlength{\tabcolsep}{5pt}
% \resizebox{0.95\textwidth}{!}{
\begin{tabular}{lcccccccc}
\toprule
\textbf{Dataset / Metric}
& \textbf{gimVI}
& \textbf{SpaGE}
& \textbf{Tangram}
& \textbf{stDiff}
& \textbf{\ac{SpaIM}}
& \textbf{SpaGene}
& \textbf{VISTA}
& \textbf{\ac{CASPER}} \\
\midrule

% seqFISH
\multicolumn{9}{c}{\textbf{seqFISH}} \\
\midrule
\ac{ARI} $\uparrow$
& $0.248$
& $0.314$
& $0.178$
& \underline{$0.329$}
& $0.180$
& $0.268$
& $0.192$
& $\boldsymbol{0.370}$ \\

\ac{AMI} $\uparrow$
& $0.398$
& \underline{$0.539$}
& $0.301$
& $0.486$
& $0.347$
& $0.456$
& $0.314$
& $\boldsymbol{0.561}$ \\

Homogeneity $\uparrow$
& $0.366$
& $\boldsymbol{0.599}$
& $0.341$
& $0.509$
& $0.371$
& $0.491$
& $0.318$
& \underline{$0.591$} \\

\ac{NMI} $\uparrow$
& $0.407$
& \underline{$0.554$}
& $0.320$
& $0.498$
& $0.362$
& $0.470$
& $0.327$
& $\boldsymbol{0.572}$ \\

\midrule

% STARmap
\multicolumn{9}{c}{\textbf{STARmap}} \\
\midrule
\ac{ARI} $\uparrow$
& $0.298$
& $0.326$
& $0.158$
& $\boldsymbol{0.545}$
& $0.126$
& \underline{$0.445$}
& $0.340$
& $0.218$ \\

\ac{AMI} $\uparrow$
& $0.423$
& $0.503$
& $0.299$
& $\boldsymbol{0.615}$
& $0.263$
& \underline{$0.566$}
& $0.483$
& $0.406$ \\

Homogeneity $\uparrow$
& $0.468$
& \underline{$0.606$}
& $0.328$
& $0.585$
& $0.302$
& $\boldsymbol{0.609}$
& $0.536$
& $0.452$ \\

\ac{NMI} $\uparrow$
& $0.428$
& $0.509$
& $0.304$
& $\boldsymbol{0.617}$
& $0.269$
& \underline{$0.569$}
& $0.487$
& $0.411$ \\

\midrule

% UC1_NI
\multicolumn{9}{c}{\textbf{UC1\_NI}} \\
\midrule
\ac{ARI} $\uparrow$
& $0.407$
& $0.437$
& $0.441$
& $0.534$
& $0.352$
& $0.504$
& $\boldsymbol{0.703}$
& \underline{$0.674$} \\

\ac{AMI} $\uparrow$
& $0.560$
& $0.628$
& $0.609$
& $0.635$
& $0.521$
& $0.682$
& $\boldsymbol{0.783}$
& \underline{$0.762$} \\

Homogeneity $\uparrow$
& $0.573$
& $0.685$
& $0.643$
& $0.629$
& $0.516$
& $0.707$
& $\boldsymbol{0.803}$
& \underline{$0.787$} \\

\ac{NMI} $\uparrow$
& $0.560$
& $0.628$
& $0.610$
& $0.635$
& $0.522$
& $0.683$
& $\boldsymbol{0.783}$
& \underline{$0.762$} \\

\midrule

% BC_data
\multicolumn{9}{c}{\textbf{BC\_data}} \\
\midrule
\ac{ARI} $\uparrow$
& \underline{$0.648$}
& $0.375$
& $0.345$
& $0.520$
& $0.291$
& $0.528$
& $\boldsymbol{0.672}$
& $0.528$ \\

\ac{AMI} $\uparrow$
& \underline{$0.729$}
& $0.597$
& $0.549$
& $0.654$
& $0.510$
& $0.661$
& $\boldsymbol{0.742}$
& $0.694$ \\

Homogeneity $\uparrow$
& \underline{$0.766$}
& $0.708$
& $0.631$
& $0.682$
& $0.566$
& $0.716$
& $\boldsymbol{0.784}$
& $0.754$ \\

\ac{NMI} $\uparrow$
& \underline{$0.729$}
& $0.597$
& $0.550$
& $0.654$
& $0.510$
& $0.661$
& $\boldsymbol{0.742}$
& $0.694$ \\
\midrule

% lungsCAN
\multicolumn{9}{c}{\textbf{lungsCAN}} \\
\midrule
\ac{ARI} $\uparrow$
& $\boldsymbol{0.572}$
& $0.330$
& $0.228$
& $0.144$
& $0.355$
& $0.167$
& \underline{$0.506$}
& $0.461$ \\

\ac{AMI} $\uparrow$
& $\boldsymbol{0.680}$
& $0.543$
& $0.431$
& $0.316$
& $0.553$
& $0.384$
& \underline{$0.678$}
& $0.640$ \\

Homogeneity $\uparrow$
& $\boldsymbol{0.678}$
& $0.577$
& $0.430$
& $0.274$
& $0.544$
& $0.399$
& \underline{$0.672$}
& $0.646$ \\

\ac{NMI} $\uparrow$
& $\boldsymbol{0.680}$
& $0.543$
& $0.431$
& $0.316$
& $0.553$
& $0.384$
& \underline{$0.678$}
& $0.640$ \\

\bottomrule
\end{tabular}%
% }
\end{table*}

\ac{SRCC} and \ac{PCC} are widely used metrics for assessing gene imputation; Yet, a high gene-wise correlation does not always ensure that cellular clustering structures are preserved \citep{tissue}. As Table~\ref{tab:clustering_results} illustrates, clustering consistency differs substantially across datasets and imputation methods, which suggests that precise gene expression imputation does not automatically lead to stronger clustering agreement. On both UC1\_NI and BC\_data, VISTA attains the highest scores for \ac{ARI}, \ac{AMI}, homogeneity, and \ac{NMI}. On the STARmap dataset, stDiff performs best for most clustering metrics, while SpaGene achieves the highest Homogeneity score. For seqFISH, \ac{CASPER}  leads \ac{ARI}, \ac{AMI}, and \ac{NMI}, while SpaGE leads Homogeneity, whereas VISTA shows comparatively lower scores. In contrast, gimVI consistently earns the top scores on all four clustering metrics for lungsCAN. These results show that the capacity to retain cellular clustering structures derived from expression differs among imputation methods and datasets. Because the reference clustering labels derived from the original ST expression profiles instead of independent cell-type annotations, these metrics measure clustering consistency and do not directly validate biological cell identities or cellular niches.
%%%%%%%%%%%%%%%%%%%%%%%%%%%%%%%%%%%%%%%%%%%%%%%%%%%%%%%%%%%%%%%%%%%%%%%%%%%%%%%%

To examine more closely whether gene imputation enhances clustering beyond what the observed genes alone provide, we performed an additional fold-wise clustering analysis. For every cross-validation fold, two expression matrices were built: (i) an observed-only matrix containing the measured training genes and (ii) an observed-plus-imputed matrix containing the measured training genes and the predicted expression of the held-out genes. Each matrix was clustered separately, applying the same clustering protocol described above. The resulting clustering assignments were then compared with those derived from the full authentic ST expression matrix. The differences in clustering agreement scores served to quantify how much imputed genes contributed to recovering cellular organization.

\begin{figure}
    \centering
    \includegraphics[width=0.96\linewidth]{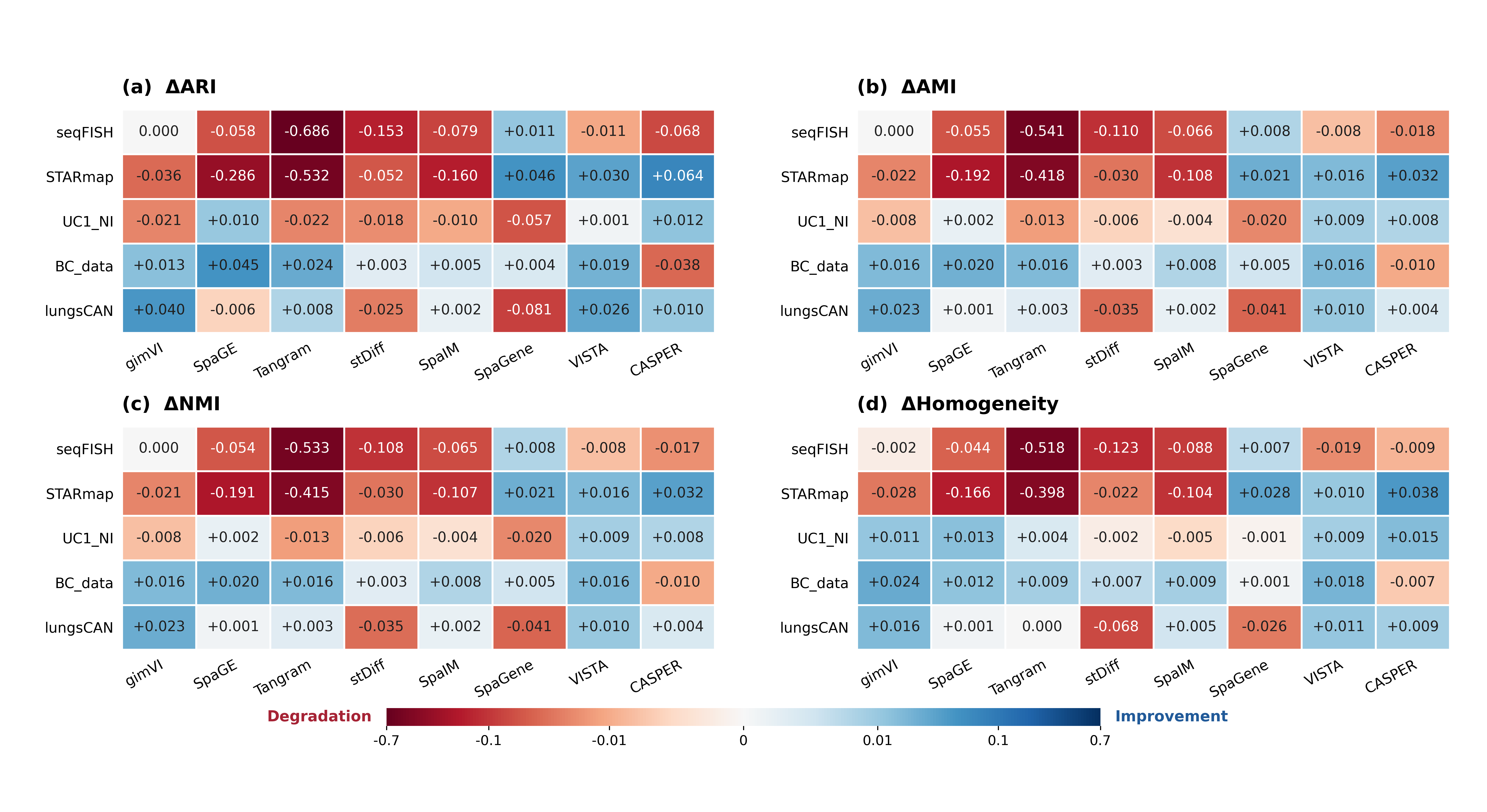}
    \caption{Impact of gene imputation on clustering agreement across five ST datasets. Each heatmap represents the mean difference (\(\Delta\)) in (a) ARI, (b) AMI, (c) NMI, and (d) homogeneity between observed-plus-imputed and observed-only expression matrices across five cross-validation folds. Positive (blue) and negative (red) values represent improved and reduced clustering agreement, respectively, relative to the clustering derived from the complete authentic ST expression matrix. A symmetric logarithmic color scale is employed to display changes of differing magnitudes.}
    \label{fig:heatmap}
\end{figure}

The results in Figure \ref{fig:heatmap} demonstrate that the inclusion of imputed genes does not consistently improve clustering agreement across datasets. On the imaging-based datasets, particularly seqFISH and STARmap, several methods exhibit a reduction in clustering agreement after incorporating imputed genes. Tangram shows the largest reduction in ARI on seqFISH (-0.686) and STARmap (-0.532), with similar trends across AMI, NMI, and homogeneity. In contrast, SpaGene on seqFISH and CASPER on STARmap exhibit improvements in clustering agreement across all four metrics.

The Xenium datasets generally exhibit smaller changes in clustering agreement. On BC\_data, SpaGE achieves the largest improvement in ARI (0.045), whereas gimVI achieves the largest improvement on lungsCAN (0.040). VISTA demonstrates consistent positive mean changes
across all four clustering metrics on three of the five datasets.

Overall, these findings suggest that incorporating imputed genes does not necessarily provide additional information beneficial for cellular clustering. Although imputation increases gene coverage, inaccuracies in the reconstructed expression profiles may alter the underlying cellular representation and reduce clustering agreement. Therefore, the utility of imputed genes for downstream clustering should be evaluated independently of gene-wise imputation accuracy.

%%%%%%%%%%%%%%%%%%%%%%%%%%%%%%%%%%%%%%%%%%%%%%%%%%%%%%%%%%%%%%%%%%%%%%%%%%%%%%%%

\subsection{Predicting Gene Biomarkers and Genes Enriched in Biological Pathways}
Pathways are groups of genes that carry out specific biological functions. Pathway enrichment analysis was conducted using relevant reference scRNA-seq data to assess the imputation performance for these genes. Data were processed, reduced in dimensionality and clustered using the Leiden algorithm. Cluster marker genes were then analysed using the Wilcoxon rank-sum test (corrected by Benjamini-Hochberg). The significant cluster-specific marker genes were combined across all clusters to create a unique marker gene list, which was then used for pathway enrichment analysis.

Pathway enrichment analysis was conducted with the Enrichr interface via GSEApy $(v1.3.1)$ \citep{Fang2023GSEApy,kuleshov2016enrichr}, using KEGG (2026 for human and 2019 for mouse),
Reactome (2024), and GO Biological Process (2026) \citep{GO2021} gene-set libraries. Pathway enrichment analysis was conducted with Enrichr’s default enrichment background, without defining a custom background gene set. Pathways with an adjusted p-value under 0.05 were recognised as significantly enriched, and the func2vis package \citep{orecchioni2022graphene} was used to remove duplicate pathway annotations within each gene-set library. For each significantly enriched pathway, the complete pathway-associated gene set was intersected with the common genes between the corresponding scRNA-seq reference and \ac{ST} datasets. The pathways were then ranked in descending order according to the number of shared pathway-associated genes. For each dataset, the five pathways with the greatest shared gene coverage were selected independently of the cross-validation predictions and imputation performance.

For each selected pathway-associated gene, the \ac{SRCC} was computed between its measured and imputed spatial gene expression profiles across spatial cells. Undefined correlation values were assigned a value of zero. The mean gene-wise \ac{SRCC} for each pathway was obtained by averaging the individual \ac{SRCC} values of the evaluated genes belonging to that pathway. This analysis evaluates the accuracy of imputing pathway-associated gene expression rather than directly measuring the recovery of biological pathway activity. Precise recovery of biologically meaningful gene expression is especially crucial for downstream analyses, such as the identification of possible biomarkers linked to disease \citep{pang2023screening, yuan2022pancancer}.

% Table shows that Tangram and SpaGE consistently achieve strong pathway-level performance across most of the evaluated pathways. Their higher gene-wise \ac{SRCC} values indicate that these methods are generally better at preserving pathway-specific expression patterns after imputation.

The mean gene-wise SRCC of imputed genes associated with selected biologically relevant pathways across five \ac{ST} datasets is presented in Table ~\ref{tab:pathwayResultTable}. Tumour growth and microenvironmental reactions in lungsCAN are influenced by mechanisms related to cell proliferation, apoptosis, immunological control, and cellular reactions to oxygen-containing substances. 
Earlier computational research focused on pathways has emphasized how important it is to identify the key biological pathways linked to lung adenocarcinoma \citep{yuan2022path}. \ac{CASPER} attains the highest \ac{SRCC} for cell proliferation (0.271) and oxygen-response-associated genes (0.242), while \ac{SpaIM} performs best on immunoregulatory interactions (0.289). In the mouse visual cortex datasets, pathways associated with neuronal development, synaptic transmission, and RHO GTPase signaling are important for neuronal organization and communication. \ac{SpaIM} attains the highest \ac{SRCC} for nervous system development in seqFISH (0.350), whereas Tangram shows strong performance on neuronal system-associated genes in STARmap (0.195). For UC1\_NI, inflammatory response, cytokine signaling, and interleukin signaling are tightly linked to the immune dysregulation that characterizes ulcerative colitis, and SpaGE consistently achieves the highest SRCC across the selected pathways (0.181–0.196). In BC\_data, pathways related to cell proliferation, migration, and neutrophil degranulation are relevant to tumor progression and immune interactions. Tangram attains the highest SRCC for positive regulation of cell migration (0.616), while CASPER performs best for neutrophil degranulation (0.409) and pathways in cancer (0.438). These results show that the accuracy of recovering pathway-associated gene expression differs across biological contexts and imputation methods. Consequently, assessing genes linked to biologically relevant pathways offers an additional perspective on imputation reliability that goes beyond aggregate gene-wise performance.

\begin{table}[htb]
\centering
\caption{Pathway-associated gene-wise SRCC across eight spatial gene expression imputation methods. For each dataset, the five significantly enriched pathways with the largest number of pathway-associated genes shared between the scRNA-seq reference and ST datasets are reported. The p-val column denotes the nominal enrichment p-value, and \# Genes denotes the number of shared pathway-associated genes. Best values are in bold, and second-best values are underlined, based on unrounded scores. Abbreviations: rgn, regulation; tms, transmission; intx, interaction; sig, signaling.}
\label{tab:pathwayResultTable}
\setlength{\tabcolsep}{2pt}
\scriptsize
\resizebox{\textwidth}{!}{%
\begin{tabular}{p{5.5cm} c c c c c c c c c c}
\toprule
Pathway & p-val & \# Genes & gimVI & SpaGE & Tangram & stDiff & \ac{SpaIM} & SpaGene & VISTA & \ac{CASPER} \\

\midrule
\multicolumn{11}{c}{\textbf{seqFISH}} \\
\midrule
Negative rgn of cellular process & $2.68\times 10^{-8}$ & 331 & 0.005 & 0.139 & \underline{0.328} & 0.037 & \textbf{0.331} & 0.146 & 0.063 & 0.159 \\

Nervous system development & $1.74\times 10^{-14}$ & 324 & 0.018 & 0.150 & \underline{0.342} & 0.049 & \textbf{0.350} & 0.132 & 0.079 & 0.179 \\

RHO GTPase cycle & $1.00\times 10^{-5}$ & 309 & 0.001 & 0.164 & \underline{0.335} & 0.045 & \textbf{0.337} & 0.162 & 0.072
 & 0.138 \\

Rgn of cell migration & $9.42\times 10^{-13}$ & 303 & 0.017 & 0.119 & \underline{0.316} & 0.039 & \textbf{0.322} & 0.135 & 0.066 & 0.119 \\

Protein modification process & $3.52\times 10^{-5}$ & 294 & 0.001 & 0.179 & 0.338 & 0.041 & \textbf{0.342} & 0.156 & 0.068 & 0.185 \\

\midrule
\multicolumn{11}{c}{\textbf{STARmap}} \\
\midrule
Nervous system development & $1.74\times 10^{-14}$ & 82 & 0.054 & 0.158 & \textbf{0.187} & 0.094 & \underline{0.187} & 0.160 & 0.044 & 0.122 \\

Chemical synaptic tms & $3.64\times 10^{-12}$ & 70 & 0.042 & 0.148 & \textbf{0.174} & 0.109 & \underline{0.165} & 0.146 & 0.042 & 0.148 \\

Neuronal system & $2.27\times 10^{-22}$ & 55 & 0.090 & 0.178 & \textbf{0.195} & 0.118 & 0.180 & 0.183 & 0.086 & \underline{0.189} \\

Neuroactive ligand--receptor intx & $2.72\times 10^{-10}$ & 52 & 0.019 & 0.092 & \underline{0.156} & 0.073 & \textbf{0.176} & 0.080 & -0.010 & 0.074 \\

Anterograde trans-synaptic sig & $4.72\times 10^{-10}$ & 49 & 0.035 & 0.149 & \textbf{0.170} & 0.104 & \underline{0.155} & 0.143 & 0.035 & 0.141 \\

\midrule
\multicolumn{11}{c}{\textbf{UC1\_NI}} \\
\midrule
Cytokine--cytokine receptor intx & $2.08\times 10^{-4}$ & 91 & 0.130 & \textbf{0.181} & \underline{0.165} & 0.044 & 0.148 & 0.141 & 0.144 & 0.164 \\

Signaling by interleukins & $1.73\times 10^{-7}$ & 82 & 0.132 & \textbf{0.196} & 0.176 & 0.054 & 0.160 & 0.158 & 0.164 & \underline{0.183} \\

Cytokine-mediated sig pathway & $3.08\times 10^{-4}$ & 76 & 0.139 & \textbf{0.185} & 0.173 & 0.049 & 0.156 & 0.154 & 0.157 & \underline{0.178} \\

Positive rgn of cytokine production & $4.89\times 10^{-10}$ & 68 & 0.139 & \textbf{0.196} & 0.178 & 0.061 & 0.161 & 0.153 & 0.156 & \underline{0.182} \\

Inflammatory response & $3.06\times 10^{-8}$ & 62 & 0.116 & \textbf{0.181} & 0.156 & 0.051 & 0.144 & 0.137 & 0.148 & \underline{0.158} \\

\midrule
\multicolumn{11}{c}{\textbf{BC\_data}} \\
\midrule
Positive rgn of cell population proliferation & $2.86\times 10^{-5}$ & 36 & 0.391 & \underline{0.514} & \textbf{0.532} & 0.283 & 0.376 & 0.380 & 0.393 & 0.404 \\

Rgn of cell migration & $5.22\times 10^{-15}$ & 31 & 0.392 & \textbf{0.413} & 0.384 & 0.284 & 0.364 & 0.380 & 0.395 & \underline{0.403} \\

Pathways in cancer & $4.58\times 10^{-7}$ & 27 & 0.423 & 0.387 & 0.361 & 0.307 & 0.400 & 0.409 & \underline{0.424} & \textbf{0.438} \\

Positive rgn of cell migration & $5.70\times 10^{-14}$ & 26 & 0.433 & \underline{0.591} & \textbf{0.616} & 0.311 & 0.402 & 0.413 & 0.435 & 0.444 \\

Neutrophil degranulation & $6.33\times 10^{-39}$ & 24 & \underline{0.396} & 0.387 & 0.361 & 0.293 & 0.380 & 0.375 & \underline{0.396} & \textbf{0.409} \\

\midrule
\multicolumn{11}{c}{\textbf{lungsCAN}} \\
\midrule
Positive rgn of cell population proliferation & $2.59\times 10^{-14}$ & 26 & 0.187 & 0.243 & \underline{0.244} & 0.070 & 0.242 & 0.211 & 0.207 & \textbf{0.271} \\

Negative rgn of apoptotic process & $5.15\times 10^{-8}$ & 26 & 0.177 & \textbf{0.240} & 0.216 & 0.048 & 0.235 & 0.174 & 0.187 & \underline{0.238} \\

Immunoregulatory intx between lymphoid/non-lymphoid cells & $1.03\times 10^{-29}$ & 25 & 0.236 & \underline{0.279} & 0.256 & 0.095 & \textbf{0.289} & 0.217 & 0.235 & 0.266 \\

Cellular response to oxygen-containing compound & $7.97\times 10^{-11}$ & 25 & 0.192 & 0.226 & 0.233 & 0.048 & \underline{0.235} & 0.202 & 0.202 & \textbf{0.242} \\

Negative rgn of programmed cell death & $6.51\times 10^{-7}$ & 25 & 0.185 & \textbf{0.247} & 0.224 & 0.053 & \underline{0.238} & 0.173 & 0.190 & 0.236 \\

\bottomrule
\end{tabular}%
}
\end{table}

% The \href{Supplementary/PathwaySupplymentory.pdf}
% {supplementary material} contains more pathway-level analyzes of gene expression imputation performance. The gene-wise Pearson correlation coefficient (PCC) for five \ac{ST} datasets is shown in Supplementary Table S1, while the gene-wise Spearman rank correlation coefficient (SRCC) is shown in Supplementary Table S2. Comparisons between the assessed imputation techniques, pathway enrichment p-values, adjusted q-values, and the number of shared genes are included in both tables.

\subsection{Performance Comparison over Highly Variant Genes}

To analyse the efficacy of different spatial gene expression imputation methods in predicting \ac{HVG}, we identified the top 1\%, 5\%, 10\%, and 25\% \ac{HVG} using a Seurat(v1.12.2) \citep{seurat} on \ac{ST} data. We then evaluated the predictive correlation of these methods using \ac{SRCC} across gene-wise distributions across five spatial datasets as shown in table \ref{tab:hvg_srcc}.

The results indicate that no single method consistently outperformed the others across all datasets. In particular, Tangram achieved the highest SRCC for the top 25\% HVGs in the STARmap dataset, with scores of 0.136. In disparity, on the seqFISH dataset, \ac{SpaIM} slightly beat Tangram, reaching an \ac{SRCC} of 0.302 compared to Tangram's 0.295. For the UC1\_NI dataset, SpaGE demonstrated the best performance, achieving an \ac{SRCC} of 0.230 for the top 25\% \ac{HVG}s. Likewise, for the breast cancer dataset (BC\_data), VISTA attained the highest SRCC, 0.352, for the top 25\% HVGs, with CASPER close behind at 0.351. 

We also observed that the \ac{SRCC} generally increased when moving from the top 1\% to the top 25\% HVGs, although a few methods displayed a different trend. Overall, these results suggest that the ability to predict highly variable genes varies significantly between methods and datasets, with no single approach consistently yielding the most accurate predictions.

\begin{table*}[!ht]
\centering
\caption[Gene-wise SRCC performance across HVG subsets]
{
Gene-wise \ac{SRCC} performance across highly variable gene
(HVG) subsets on five \ac{ST} datasets.
The best values are shown in \textbf{bold}, and the
second-best values are \underline{underlined}.
Rankings are determined using unrounded values.
Here \emph{n} (\#Genes) denotes the number of selected HVGs.
The HVG subsets were constructed from the common genes
between the corresponding \ac{ST} and scRNA-seq datasets.
}
\label{tab:hvg_srcc}
\scriptsize
\setlength{\tabcolsep}{4pt}
\renewcommand{\arraystretch}{1.05}

\resizebox{0.9\textwidth}{!}{
\begin{tabular}{lccccccccc}
\toprule
\textbf{Top \%} &
\textbf{\#Genes} &
\textbf{gimVI} &
\textbf{SpaGE} &
\textbf{Tangram} &
\textbf{stDiff} &
\textbf{SpaIM} &
\textbf{SpaGene} &
\textbf{VISTA} &
\textbf{CASPER} \\
\midrule

% ==========================================
% seqFISH
% ==========================================

\multicolumn{10}{c}{\textbf{seqFISH}} \\
\midrule

1\% & 98
& 0.004
& 0.117
& \underline{0.279}
& 0.034
& \textbf{0.292}
& 0.219
& 0.057
& 0.046 \\

5\% & 490
& 0.008
& 0.120
& \underline{0.285}
& 0.027
& \textbf{0.293}
& 0.239
& 0.074
& 0.097 \\

10\% & 979
& 0.006
& 0.124
& \underline{0.288}
& 0.025
& \textbf{0.296}
& 0.248
& 0.070
& 0.106 \\

25\% & 2446
& 0.013
& 0.130
& \underline{0.295}
& 0.025
& \textbf{0.302}
& 0.257
& 0.077
& 0.108 \\

\midrule

% ==========================================
% STARmap
% ==========================================

\multicolumn{10}{c}{\textbf{STARmap}} \\
\midrule

1\% & 10
& 0.007
& 0.099
& \underline{0.166}
& 0.070
& \textbf{0.172}
& 0.093
& -0.034
& 0.126 \\

5\% & 50
& 0.025
& \underline{0.111}
& \textbf{0.115}
& 0.078
& 0.102
& 0.100
& 0.023
& 0.076 \\

10\% & 100
& 0.029
& 0.110
& \textbf{0.125}
& 0.086
& 0.103
& \underline{0.111}
& 0.047
& 0.080 \\

25\% & 249
& 0.032
& 0.119
& \textbf{0.136}
& 0.085
& 0.121
& \underline{0.122}
& 0.051
& 0.091 \\

\midrule

% ==========================================
% UC1_NI
% ==========================================

\multicolumn{10}{c}{\textbf{UC1\_NI}} \\
\midrule

1\% & 5
& 0.062
& \textbf{0.170}
& 0.137
& 0.055
& 0.117
& 0.132
& 0.146
& \underline{0.148} \\

5\% & 23
& 0.098
& \textbf{0.190}
& 0.158
& 0.060
& 0.131
& 0.158
& \underline{0.182}
& 0.178 \\

10\% & 46
& 0.119
& \textbf{0.208}
& 0.176
& 0.073
& 0.153
& 0.178
& 0.192
& \underline{0.195} \\

25\% & 114
& 0.139
& \textbf{0.230}
& 0.198
& 0.091
& 0.172
& 0.191
& 0.213
& \underline{0.216} \\

\midrule

% ==========================================
% BC_data
% ==========================================

\multicolumn{10}{c}{\textbf{BC\_data}} \\
\midrule

1\% & 4
& 0.110
& 0.105
& 0.108
& 0.070
& \textbf{0.134}
& 0.102
& \underline{0.113}
& 0.096 \\

5\% & 16
& 0.254
& 0.257
& 0.244
& 0.181
& \textbf{0.263}
& 0.232
& \underline{0.257}
& 0.248 \\

10\% & 31
& 0.328
& 0.323
& 0.314
& 0.245
& 0.320
& 0.306
& \textbf{0.335}
& \underline{0.329} \\

25\% & 77
& 0.347
& 0.349
& 0.334
& 0.252
& 0.331
& 0.327
& \textbf{0.352}
& \underline{0.351} \\

\midrule

% ==========================================
% lungsCAN
% ==========================================

\multicolumn{10}{c}{\textbf{lungsCAN}} \\
\midrule

1\% & 3
& 0.115
& 0.149
& 0.108
& 0.015
& \textbf{0.171}
& 0.130
& 0.132
& \underline{0.168} \\

5\% & 15
& 0.171
& \textbf{0.233}
& 0.190
& 0.004
& 0.175
& 0.183
& 0.159
& \underline{0.216} \\

10\% & 29
& 0.155
& \textbf{0.209}
& 0.189
& 0.010
& 0.164
& 0.173
& 0.141
& \underline{0.207} \\

25\% & 73
& 0.160
& \underline{0.222}
& 0.196
& 0.033
& 0.197
& 0.175
& 0.172
& \textbf{0.222} \\

\bottomrule
\end{tabular}
}
\end{table*}

The \ac{HVG} subsets were built by first determining the genes shared between the \ac{ST} and \ac{scRNA-seq} datasets, and then ranking those genes according to their expression variability in the full authentic ST expression matrix. The highest 1\%, 5\%, 10\%, and 25\% \ac{HVG} subsets were chosen with ceiling rounding, using the total count of common genes as the denominator. This \ac{HVG} selection was carried out solely for post hoc evaluation and had no effect on model training, input feature selection, or hyperparameter optimization.
%%%%%%%%%%%%%%%%%%%%%%%%%%%%%%%%%%%%%%%%%%%%%%%%%%%%%%%%
\begin{figure}
    \centering
    \includegraphics[width=0.875\linewidth]{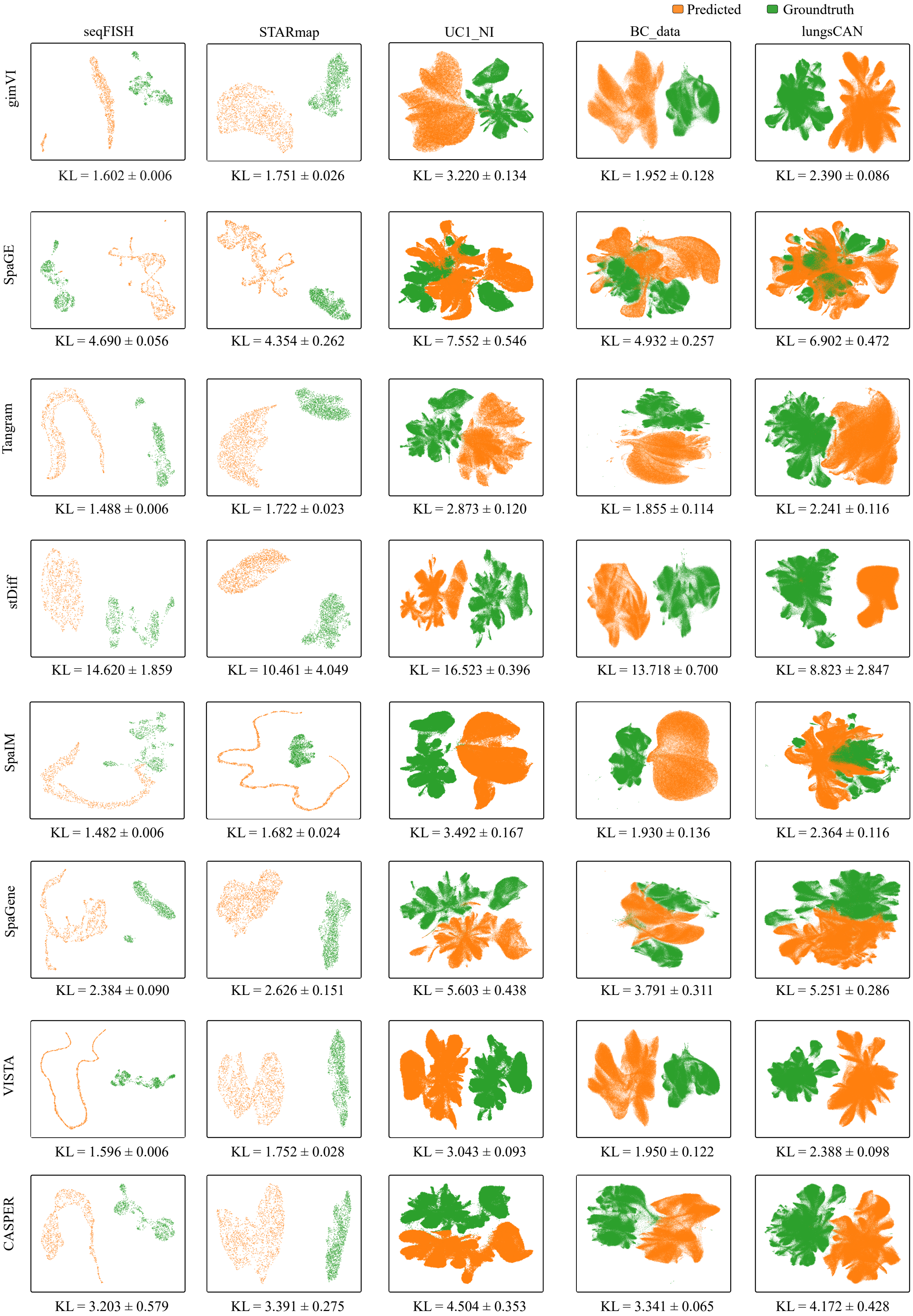}
    \caption{UMAP representation of observed and imputed spatial gene expression profiles across five datasets. Each row represents a different gene imputation method, and each column represents a dataset. The Kullback-Leibler (KL) divergence calculated on per gene is shown below each panel to quantify distributional differences between observed and imputed expressions and is reported as mean $\pm$ standard deviation across five folds. \ac{UMAP} provides a qualitative visualization of gene expression in lower dimensions, and KL divergence provides a numerical measure of the divergence between distributions.}
    \label{fig:KL_div}
\end{figure}

As Figure \ref{fig:KL_div} illustrates, SpaIM attains the lowest KL divergence on seqFISH, STARmap, while on UC1\_NI, BC\_data and lungsCAN datasets, Tangram attains the lowest KL divergence, indicating improved distributional agreement between the measured and imputed gene expression profiles. In the same way, gimVI and VISTA perform competitively while keeping comparatively low KL divergence values across datasets. On the other hand, stDiff has the largest KL divergence across all datasets, indicating significant differences between the ground truth and anticipated distributions. Although there is a discernible visual overlap between forecasts and ground truth in a number of datasets, SpaGE and SpaGene indicate intermediate-to-high divergence. While generally showing larger divergence than Tangram, \ac{SpaIM}, gimVI, and VISTA, CASPER exhibits moderate divergence, outperforming SpaGE and stDiff across all five datasets and SpaGene on three datasets. Overall, these results show that the distributional reconstruction abilities of the assessed techniques varied significantly.

\subsection{Impact of Gene Sparsity on Imputation Performance}
\label{sec:sparsity_analysis}
\
Gene sparsity is an important characteristic of \ac{ST} data that can 
influence the accuracy of gene imputation methods. To investigate 
this relationship, we calculated gene-wise sparsity as the percentage 
of spatial cells exhibiting zero expression for a given gene, 
defined as
\begin{equation*}
    S_g = \frac{100}{N} \sum_{i=1}^{N}
    \mathbb{I}(x_{ig}=0),
\end{equation*}
where $S_g$ denotes the sparsity percentage of gene $g$, $N$ represents the total number of spatial cells, $x_{ig}$ denotes the authentic expression of gene $g$ in cell $i$, and $\mathbb{I}(\cdot)$ is the indicator function. Based on their sparsity levels, genes were divided into ten equal-width intervals ranging from 0--10\% to 90--100\%. The mean gene-wise \ac{SRCC} was computed for each interval across the eight imputation methods.

\begin{figure}
    \centering
    \includegraphics[width=0.9\linewidth]{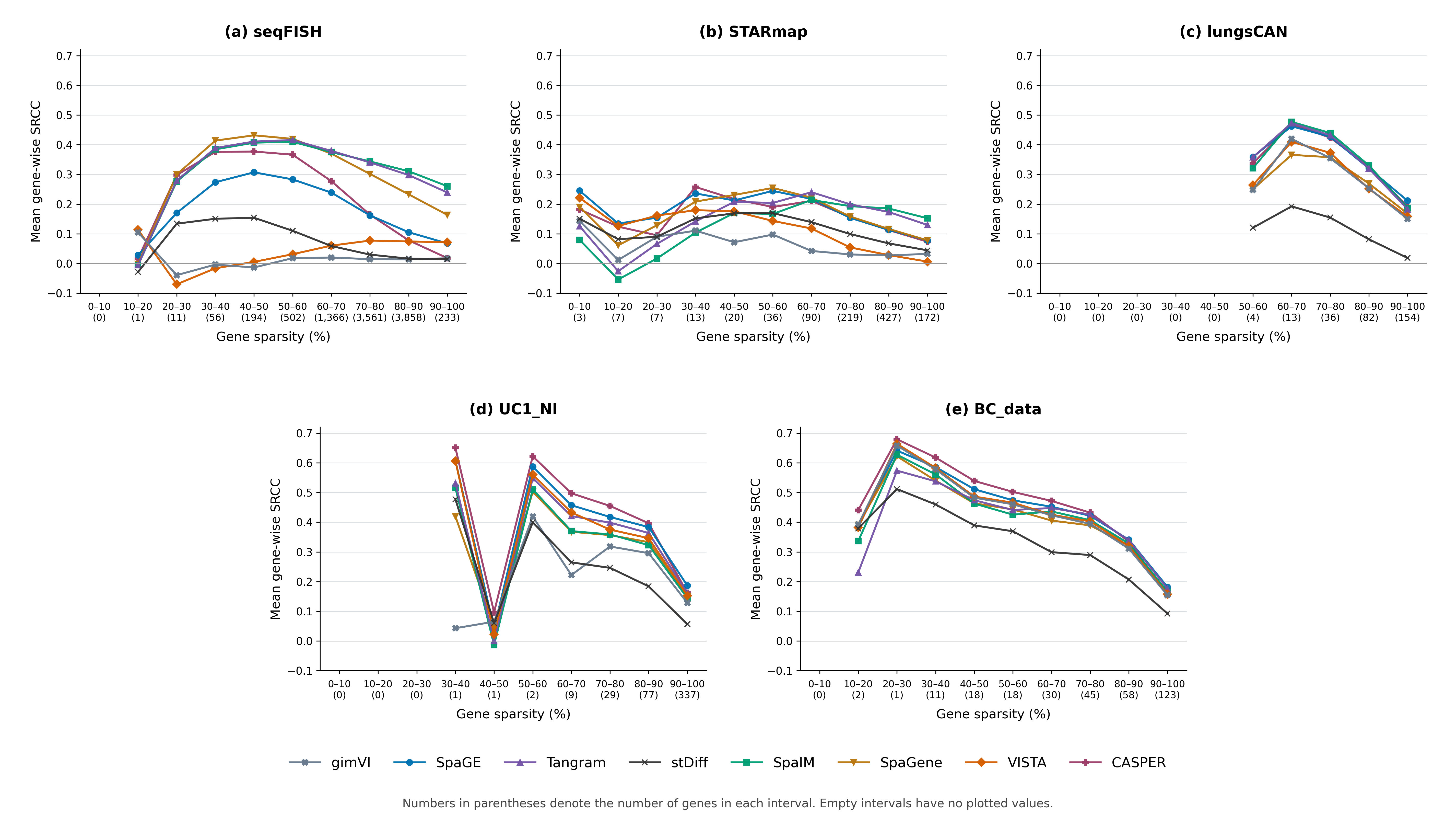}
    \caption{Relationship between gene sparsity and spatial gene imputation performance. Mean gene-wise SRCC of eight imputation methods across ten equal-width gene sparsity intervals for all datasets}
    \label{fig:sparsity_analysis}
\end{figure}

As shown in Figure ~\ref{fig:sparsity_analysis}, the relationship between gene sparsity and imputation accuracy varies across datasets and methods. For seqFISH, most methods show an initial rise in \ac{SRCC} at low-to-moderate sparsity levels, followed by a gradual decrease as sparsity rises. SpaGene attains comparatively higher \ac{SRCC} at moderate sparsity levels, while SpaIM and Tangram sustain relatively higher performance in the sparsest intervals. In STARmap, method performance varies across sparsity intervals, with SpaIM and Tangram showing comparatively better performance.

For lungsCAN, most methods reach their highest \ac{SRCC} within the 60--70\% sparsity interval, after which a gradual decline follows toward the 90--100\% interval. Likewise, in BC\_data, most methods reach their highest correlations in the 20--30\% sparsity interval, with performance dropping as sparsity rises and learning becomes more difficult. CASPER shows comparatively higher SRCC across multiple sparsity intervals in BC\_data and UC1\_NI. Nevertheless, fluctuations in intervals containing only one or a few genes should be interpreted with caution, since these results may not reflect the methods' general performance

Overall, the results show that imputation accuracy does not necessarily decline monotonically as gene sparsity increases. Nonetheless, most methods show decreased performance at higher sparsity levels, especially in the 90--100\% interval. The relative rankings of the methods also differ across sparsity intervals, which suggests that their robustness to gene sparsity is dataset-dependent. In addition, the uneven distribution of genes across sparsity intervals underscores that aggregate performance metrics may be dominated by sparsity groups that are highly represented. Consequently, sparsity-aware evaluation offers a complementary perspective for assessing the robustness and practical applicability of spatial gene imputation methods.

\section{Discussion}

We benchmarked eight spatial gene-expression imputation methods on five paired \ac{ST}-\ac{scRNA-seq} datasets, evaluating individual genes, cellular annotations, and pathway-level signal. Three key messages emerge. No method is best everywhere, and absolute accuracy is modest. The best method depends on the data regime. And it also depends on the endpoint, because gene-level accuracy, error, cellular structure and pathway preservation often disagreed.

\subsection{Alignment and mapping methods are the most dependable for gene-level recovery}

SpaGE and Tangram proved to be competitive in reconstructing the gene-wise patterns of expression over the assessed datasets (Table~\ref{tab:baseline_comparison}). SpaGE showed the best \ac{PCC} in lungsCAN ($0.387$) and breast cancer ($0.403$) datasets, whereas \ac{CASPER} showed the best \ac{PCC} in UC1\_NI ($0.341$). As for the image-based datasets, \ac{SpaIM} showed that \ac{PCC} in seqFISH ($0.227$), slightly outperforming Tangram (0.225). Tangram demonstrated the best PCC in STARmap (0.173), outperforming SpaIM (0.172). This demonstrates that the alignment-based and mapping-based approaches are still competitive in various types of spatial profiling.

This result is consistent with Table~\ref{tab:design}: the three top methods on Xenium data (SpaGE, \ac{CASPER}, Tangram) all link each spatial cell explicitly to reference cells or cell-type centroids, whereas the methods relying on shared or translated latent spaces generally trailed them. The comparison of these eight methods and several design factors varying together suggest that this is an association and not a causal explanation. It does suggest that a direct, interpretable correspondence to the reference may matter more than added model capacity when few genes are observed.

\subsection{Data regime reshapes the ranking}

The rankings were stable across the three Xenium datasets (hundreds of genes, many cells) but changed on the two datasets (seqFISH, STARmap; large panels, about a thousand cells). There, \ac{CASPER} dropped in rank, \ac{ST} became competitive despite being among the weakest methods on Xenium, and gimVI and VISTA fell to near-zero correlation. Tangram was therefore the most platform-independent method, whereas SpaGE and \ac{CASPER} are better described as strong choices for Xenium-type data. \ac{PCC} was also higher on the human Xenium datasets than on the mouse cortex datasets, but technology, species, cell number and panel size are confounded here (Table~\ref{tab:datasets}), so we do not attribute the differences to any single factor. Cell-type composition and the number of observed genes available to fit a model are plausible contributors that remain to be tested.

\subsection{Gene sparsity influences imputation reliability}
Gene sparsity proved to be an important factor linked to imputation performance across the ST datasets evaluated (Figure \ref{fig:sparsity_analysis}). Although gene-wise SRCC did not decline monotonically as sparsity increased, most methods showed reduced performance for highly sparse genes, especially in the 90–100\% sparsity interval. One possible explanation is that the limited number of cells with non-zero expression makes it harder to recover gene-specific expression patterns. In addition, the methods' relative rankings changed across sparsity intervals, suggesting that their robustness to sparsity varies by dataset. Because genes are distributed unevenly across sparsity intervals, aggregate correlation scores may mask differences in imputation performance for rarely expressed genes. This matters especially when examining biomarkers linked to rare cell populations. Consequently, choosing a method and interpreting imputed expression should take gene sparsity into account, together with dataset characteristics and downstream biological goals.

\subsection{Different endpoints reward different methods}

The metrics frequently disagreed. Tangram achieved the highest correlation on seqFISH yet by far the worst \ac{MAPE}, consistent with its cosine-based objective, which constrains the pattern of a gene across locations but not its scale. Conversely, gimVI had the best (lowest) \ac{MAPE} on the imaging datasets while being the least correlated method. Because \ac{MAPE} can be lowered by conservative, shrunken predictions, it should not be read as evidence of accurate recovery. VISTA was the exception, ranking first or second by \ac{MAPE} on every dataset while retaining moderate correlation on Xenium datasets.

Cellular organization was best preserved by different methods than gene-level accuracy (Table~\ref{tab:clustering_results}). VISTA gave the best clustering on the two larger Xenium datasets, gimVI on lungsCAN and stDiff on STARmap, each despite modest correlation. \ac{CASPER} was the most balanced, placing among the top three on four of five datasets while remaining a leading correlation method on Xenium datasets. VISTA is the only method that uses spatial coordinates, and its performance on dense Xenium sections but weakness on the sparsely sampled imaging data suggests that spatial neighborhoods help recover cell-state structure when tissue is densely sampled, though not individual genes. %Since VISTA differs from the other methods in other respects too, this remains a hypothesis.

Pathway-level results (Table~\ref{tab:pathwayResultTable}) largely followed the gene-level ranking but showed context dependence. SpaIM obtained the highest SRCC for all of the selected
pathways in seqFISH, while Tangram performed the best on multiple neuronal and synaptic pathways in STARmap. Conversely, SpaGE consistently recorded the highest SRCC for the selected cytokine and inflammatory pathways in UC1\_NI. In breast cancer, Tangram achieved the highest \ac{SRCC} for genes associated with positive regulation of cell population proliferation and cell migration, whereas SpaGE performed best for regulation of cell migration. \ac{CASPER} achieved the highest \ac{SRCC} for pathways in cancer and neutrophil degranulation. One speculative reading is that pathways of broadly expressed genes favour direct mapping, whereas pathways tied to specific cell populations favor methods that model cell types explicitly. Highly variable genes were not systematically easier to predict than the full gene set (Table~\ref{tab:hvg_srcc}), and the smallest subsets contain too few genes to be informative. Overall, pathway-focused studies should validate the pathways of interest rather than rely on genome-wide scores.

The complementary fold-wise clustering analysis shows that improving gene coverage via imputation does not always enhance the recovery of cellular organization. In multiple instances, clustering using only the observed genes shows closer agreement with the authentic \ac{ST} clustering than clustering using both observed and imputed genes.The complementary analysis of clustering across folds indicates that enhancing gene coverage through imputation does not consistently improve the recovery of cellular organization. In several cases, clustering based solely on the observed genes agrees more closely with the authentic \ac{ST} clustering than clustering that uses both observed and imputed genes. Therefore, gene imputation should not be considered an inherently beneficial preprocessing step for clustering, and its utility should be assessed against an observed-only baseline.

\subsection{Practical guidance and limitations}

Table~\ref{tab:guidance} summarizes our recommendations. In short, SpaGE, Tangram and \ac{CASPER} are the safest choices for gene-wise recovery and pathway scoring, with Tangram preferred for imaging data. Additionally, VISTA and \ac{CASPER} are preferable for cell-state identification on large Xenium sections. Methods should not be chosen on \ac{MAPE} alone, and imputed values from every method should be treated as noisy estimates, so conclusions are better drawn from aggregates such as pathway scores or cluster composition than from single gene expression recovery.

The suggestions for choosing imputation techniques based on particular analytical goals and dataset properties are compiled in Table~\ref{tab:guidance}. While \ac{SpaIM} and Tangram perform better on imaging-based datasets, SpaGE consistently performs well on Xenium-type datasets for gene-wise expression recovery. The efficacy of SpaGE for immune-related pathways, Tangram for neuronal pathways, and CASPER for cancer-associated pathways is further demonstrated by pathway-level examination. In terms of cellular organization, VISTA attains the highest clustering consistency on UC1\_NI and BC\_data, while CASPER, stDiff, and gimVI attain the highest ARI on seqFISH, STARmap, and lungsCAN, respectively. While lower prediction error does not always translate into stronger gene-wise correlation, VISTA and gimVI typically obtain lower MAPE values. These results highlight the need of choosing a method based on the particular downstream analysis rather than just one evaluation metric. Additionally, biological results should be backed up by complementary analyzes and validation, and imputed expression values should be interpreted carefully, especially at the individual gene level.

\begin{table}[t]
\centering
\caption{Empirical guidance for selecting gene-expression imputation
methods based on analysis goals and dataset characteristics. Xenium-type datasets include lungsCAN, UC1\_NI, and BC\_data, while the other imaging-based ST datasets were generated
using seqFISH+ and STARmap technologies. Recommendations are based on observed performance across five datasets and should be validated for other tissues and platforms. Here, the \textcolor{blue}{methods} are represented by blue and \textcolor{red}{datasets} are represented by red colors.}
\label{tab:guidance}

\scriptsize
\renewcommand{\arraystretch}{1.3}
\setlength{\tabcolsep}{4pt}

\begin{tabular}{p{3.5cm}p{6.75cm}p{6.5cm}}
\toprule

\textbf{Analysis goal}
& \textbf{Xenium datasets}
& \textbf{seqFISH+ and STARmap datasets} \\

\midrule

Gene-wise correlation
& \textcolor{blue}{SpaGE}
  (\textcolor{red}{lungsCAN}, \textcolor{red}{BC\_data});
  \textcolor{blue}{\ac{CASPER}}
  (\textcolor{red}{UC1\_NI}, PCC);
  \textcolor{blue}{SpaGE}
  (\textcolor{red}{UC1\_NI}, SRCC)
& \textcolor{blue}{\ac{SpaIM}}
  (\textcolor{red}{seqFISH});
  \textcolor{blue}{Tangram}
  (\textcolor{red}{STARmap}, PCC);
  \textcolor{blue}{\ac{SpaIM}}
  (\textcolor{red}{STARmap}, SRCC) \\

% \midrule

Low gene-wise \ac{MAPE}
& \textcolor{blue}{VISTA}
  (\textcolor{red}{lungsCAN},
   \textcolor{red}{UC1\_NI},
   \textcolor{red}{BC\_data})
& \textcolor{blue}{gimVI}
  (\textcolor{red}{seqFISH},
   \textcolor{red}{STARmap}) \\

\cdashline{1-3}

Cellular organisation
& \textcolor{blue}{gimVI}
  (\textcolor{red}{lungsCAN});
  \textcolor{blue}{VISTA}
  (\textcolor{red}{UC1\_NI},
   \textcolor{red}{BC\_data})
& \textcolor{blue}{\ac{CASPER}}
  (\textcolor{red}{seqFISH});
  \textcolor{blue}{stDiff}
  (\textcolor{red}{STARmap}) \\

\cdashline{1-3}

Pathway-associated gene recovery
& \textcolor{blue}{SpaGE}
  (\textcolor{red}{UC1\_NI}, inflammatory pathways);
  \textcolor{blue}{\ac{CASPER}}
  (selected \textcolor{red}{lungsCAN} and
   \textcolor{red}{BC\_data} pathways);
  \textcolor{blue}{Tangram}
  (\textcolor{red}{BC\_data},
   proliferation and positive regulation of migration);
  \textcolor{blue}{\ac{SpaIM}}
  (\textcolor{red}{lungsCAN},
   immunoregulatory interactions)
& \textcolor{blue}{\ac{SpaIM}}
  (\textcolor{red}{seqFISH});
  \textcolor{blue}{Tangram} and
  \textcolor{blue}{\ac{SpaIM}}
  (\textcolor{red}{STARmap},
   depending on pathway)
\\

\cdashline{1-3}

HVG recovery (top 25\%)
& \textcolor{blue}{SpaGE} /
  \textcolor{blue}{\ac{CASPER}}
  (\textcolor{red}{lungsCAN});
  \textcolor{blue}{SpaGE}
  (\textcolor{red}{UC1\_NI});
  \textcolor{blue}{VISTA}
  (\textcolor{red}{BC\_data})
& \textcolor{blue}{\ac{SpaIM}}
  (\textcolor{red}{seqFISH});
  \textcolor{blue}{Tangram}
  (\textcolor{red}{STARmap}) \\

\cdashline{1-3}
Sparsity-aware gene recovery &
\textcolor{blue}{CASPER} (comparatively higher across several sparsity
intervals in \textcolor{red}{UC1\_NI} and \textcolor{red}{BC\_data}; dataset-dependent) &
\textcolor{blue}{SpaIM / Tangram} (comparatively higher performance
at higher sparsity levels) \\
\midrule
Use with caution
& \textcolor{blue}{stDiff}
  (low correlations and high MAPE
  on multiple datasets)
& \textcolor{blue}{gimVI}/
  \textcolor{blue}{VISTA}
  (low correlations);
  \textcolor{blue}{stDiff}
  (low correlations and relatively high MAPE) \\

\bottomrule
\end{tabular}
\end{table}

There are several limitations to our benchmarking. Five datasets cannot separate the effects of technology, tissue, cell number and panel size. Gene-wise cross-validation keeps the same cells and matched reference, so it does not test generalization to new samples or unmatched references. \ac{MAPE} is sensitive to near-zero values and methods were run with their original settings without extensive tuning. Future methods should be assessed on biologically grounded endpoints alongside gene-level metrics and across technologies, since strong aggregate reconstruction does not ensure preservation of cellular structure or pathway-level signal.

\section{Code Availability}

The benchmarking framework, preprocessing scripts, evaluation procedures and visualization code are publicly available at: \url{https://github.com/AI4Med-Lab/Gene_imputation_methods}

\section{Supplementary Material}
The supplementary material contains detailed mathematical formulations of the evaluation metrics, as well as procedures for metric aggregation and statistical significance testing, as presented in Supplementary Section S1. Supplementary Section S2 delineates the data preprocessing protocol, which encompasses cell and gene filtering, common-gene identification, alignment of expression matrices, library-size normalization, as well as log-transformation. Supplementary Table S4 offers an overview of the general hyperparameters. Also, supplementary material gives experimental results of another four gene expression imputation algorithms, namely uniPort \citep{uniport}, PASTA \citep{PASTA}, scGPD \citep{scGPD}, and stAI \citep{stAI}, which have been compared to the eight methods from the main manuscript. The Supplementary Table S1 shows \ac{PCC}, \ac{SRCC}, and \ac{MAPE} scores for these methods, along with other benchmarked methods. The Supplementary Tables S2 and S3 provide the clustering analysis results and the results of pathway-associated gene expression analysis, respectively. Supplementary Table S4 provides an overview of the general hyperparameter configurations considered across the benchmarked methods, covering training, architectural, and regularization parameters. The Supplementary Figures FS1 and FS2 show \ac{UMAP} plots with Kullback–Leibler (KL) divergence scores and an HVG performance analysis as a line plot, respectively. Supplementary Figure FS3 provides a comparison of gene imputation performance across varying gene sparsity levels, whereas Supplementary Figure FS4 depicts the effect of incorporating imputed genes on the agreement of cellular clustering across the five spatial transcriptomics datasets.

\bibliographystyle{unsrt} % Many Frontiers journals use the numbered referencing system, to find the style and resources for the journal you are submitting to: https://zendesk.frontiersin.org/hc/en-us/articles/360017860337-Frontiers-Reference-Styles-by-Journal
\bibliography{test} % Add as needed if the correction includes referenced data

%%% Upload the *bib file along with the *tex file and PDF on submission if the bibliography is not in the main *tex file

% If this corrigendum relates to a figure or figures please upload it/them when submitting the article. Frontiers will add the figures at the end of the provisional pdf automatically
% The use of LaTeX coding to draw Diagrams/Figures/Structures should be avoided. They should be external callouts including graphics.

% End of template, if you would like to request a correction for a reason not seen here, please contact the journal’s Editorial Office

\end{document}